\documentclass[twocolumn]{aastex631}

\usepackage{longtable}

\journalinfo{Accepted for publication in ApJ}

\received{June 9, 2021}
\accepted{December 8, 2026}

\begin{document}

\title{The Cluster Evolutionary Reference Ensemble at Low-$z$ (CEREAL) Sample of Galaxy Clusters II: Thermodynamic Profiles and Cool Core Properties}

\author[0000-0001-6699-1300]{Laurel White}
\affiliation{Massachusetts Institute of Technology \\
77 Massachusetts Avenue \\
Cambridge, MA 02139, USA}

\author[0000-0001-5226-8349]{Michael McDonald}
\affiliation{Massachusetts Institute of Technology \\
77 Massachusetts Avenue \\
Cambridge, MA 02139, USA}

\author[0000-0001-7271-7340]{Julie Hlavacek-Larrondo}
\affiliation{Département de Physique, Université de Montréal \\ Succ. Centre-Ville \\ Montréal, Québec, H3C 3J7, Canada}

\author[0000-0003-3521-3631]{Taweewat Somboonpanyakul}
\affiliation{Department of Physics, Faculty of Science, Chulalongkorn University \\ 254 Phyathai Road \\ Patumwan, Bangkok 10330, Thailand}

%% automatically takes care of all commas and ''and''s between authors names.


\begin{abstract}

Following a recent morphological study of the Cluster Evolutionary Reference Ensemble At Low-z (CEREAL) sample, we conduct a comprehensive thermodynamic analysis of galaxy clusters in the local Universe. CEREAL comprises 168 low-redshift ($z\sim0.15$) \textit{Planck}-selected clusters observed by \textit{Chandra}. The well-understood selection function identifies the descendants of high-$z$ progenitors discovered using contemporary Sunyaev-Zel'dovich surveys, allowing CEREAL to anchor evolutionary studies of cluster properties. Here, we use spatially-resolved spectroscopy from \textit{Chandra} to model radially-dependent density and temperature profiles for all CEREAL clusters. From these, we derive entropy and pressure profiles. We calculate robust cool-core fractions using a central entropy cut of $K_0<30$ keV~cm$^2$, finding values of $0.12^{+0.03}_{-0.03}$ for high-mass (4.5-10$\times 10^{14} M_\odot$) clusters and $0.20^{+0.06}_{-0.05}$ for low-mass (2-4.5$\times 10^{14} M_\odot$) clusters. We find no evidence for a trend in the cool-core fraction with mass, in contrast to simulations like Magneticum and IllustrisTNG, which find more cool-cores in group-mass halos than in clusters. We compare various metrics used to delineate cool-core systems, providing a framework for converting between several different cool-core indicators. We present ``universal'' cluster temperature and pressure profiles for a well-selected cluster population. We find average profiles that largely agree between the low-mass and high-mass systems as well as with those published previously, with the caveat that the median CEREAL system has an isothermal core, rather than a cool core (as is often found in X-ray-selected samples). Finally, we test the pressure profiles for self-similar mass dependence, finding that self-similarity is violated at intermediate radii, consistent with previous works.

\end{abstract}

%% but this old ''keyword'' functionality is maintained in case authors want

\section{Introduction} \label{sec:intro}

As the largest gravitationally bound systems in the Universe, galaxy clusters serve as astronomical laboratories that house some of the most extreme phenomena, like the cooling and heating of hot plasma at keV temperatures and the precise regulation of properties of the intracluster medium (ICM) by supermassive black holes. As such, galaxy clusters are uniquely suited to facilitate the study of black hole feedback at the high mass end and the role of black hole feedback in setting the thermodynamic properties of cluster cores \citep{2007ARA&A..45..117M, 2012ARA&A..50..455F, 2022PhR...973....1D}.

Being gravity dominated, clusters tend to exhibit self-similarity in their thermodynamic profiles. Extensive work has been done to characterize ``universal'' profiles describing cluster temperatures \citep[e.g.,][]{2006ApJ...640..691V}, pressures \citep[e.g.,][]{2010A&A...517A..92A, 2013A&A...550A.131P, 2014ApJ...794...67M}, and entropies \citep[e.g.,][]{2009ApJS..182...12C}. These studies have demonstrated broad agreement in cluster properties at large radius, consistent with expectations from simple models of structure formation. However, variations in central temperatures and densities due to cooling and black hole feedback break self-similarity in cluster cores and impact the innermost regions of the profiles \citep{2017ApJ...843...28M, 2021ApJ...910...14G}. Works by \cite{2010A&A...521A..64S}, \cite{2010A&A...513A..37H}, and \cite{2015MNRAS.449..199M} have established metrics for the degree of cooling in cluster cores that rely on X-ray data. Many studies \citep[e.g.,][]{2013ApJ...774...23M, 2015MNRAS.447.3723P, 2016MNRAS.456.4020M, 2017ApJ...843...28M, 2018MNRAS.474.1065S, 2021ApJ...910...14G, 2023ApJ...948...49R} have used these probes in combination with thermodynamic profiles to study cluster cooling properties across a range of redshifts, finding them to be surprisingly stable. Further, there have been extensive studies establishing the relationship between cluster core thermodynamics and the presence of ongoing star formation and black hole jets, as probed by optical spectroscopy and radio data, respectively \citep[e.g.,][]{2008ApJ...683L.107C, 2012A&A...539A.105S, 2018MNRAS.477.3583R, 2018ApJ...858...45M}.

Such studies of the average thermodynamic properties of the ICM have historically relied on X-ray-selected \citep[e.g.;][]{
2004A&A...425..367B, 2006ApJ...640..691V, 2007A&A...469..363B, 2007ApJS..172..561B, 2009ApJS..182...12C, 2010A&A...513A..37H, 2010A&A...517A..92A} and Sunyaev Zel'dovich-selected \citep[e.g.;][]{2013A&A...550A.131P, 2014ApJ...794...67M, 2017ApJ...843...76A, 2021ApJ...914...58A, 2020ApJ...892..102L, 2021A&A...650A.104C} samples of galaxy clusters. The former are inherently biased toward relaxed systems with cool, dense cores that exhibit X-ray high emissivity. The integrated Sunyaev-Zel'dovich (SZ) effect, on the other hand, provides a selection that is less biased to the cooling properties in the core \citep{2015ApJ...802...34L, 2017MNRAS.468.1917R, 2024MNRAS.534.2378K} and works as follows. The hot plasma in galaxy clusters causes inverse Compton scattering of photons from the cosmic microwave background \citep[CMB;][]{1972CoASP...4..173S}. This upscattering leads to a dearth of CMB photons compared to expectation at low frequencies, creating holes in CMB maps signaling the presence of clusters. The strength of this SZ signal depends on the integrated gas pressure in the cluster, which scales with the total mass of the cluster. Therefore, implementing a cut based on the strength of the SZ signal is broadly similar to implementing a mass cut. We take advantage of this fact in compiling the Cluster Evolutionary Reference Ensemble at Low-z (CEREAL) sample---a sample of low-redshift galaxy clusters with a well-understood, minimally biased (against cooling properties) SZ selection. The primary goal of the CEREAL sample is to serve as an anchor for evolutionary studies, particularly those focusing on cluster cores. In the coming years, modern SZ surveys like SPT-3G will aid us in compiling more intermediate- and high-redshift samples as in, for example, \cite{2013ApJ...774...23M, 2017ApJ...843...76A, 2021ApJ...914...58A} and \cite{2021ApJ...918...43R}. The power of such samples to give insight into the evolution of cluster properties is contingent on our understanding of the population at low redshift, and the CEREAL sample is designed specifically to closely match the selection of the high-redshift samples.

Recent work on the CEREAL sample involved an imaging analysis that probed morphological properties like dynamical state and the presence of cool cores as well as provided constraints on the occurrence rate of X-ray-bright central AGN \citep[][hereafter, Paper I]{2026ApJ..1000..252W}. Additionally, we completed a multiwavelength study of luminosity, jet power, and star formation in Abell 1885---a CEREAL system with a highly-accreting central AGN \citep{2025ApJ...988...24W}. Here, we use X-ray spectroscopy to extract the thermodynamic properties of the ICM for the CEREAL clusters. We capitalize on our well-selected sample to provide new constraints on the universal temperature and pressure profiles. Further, we exploit the large mass range covered by the CEREAL sample to examine how the pressure scales with mass. For this paper, we use a standard $\Lambda$CDM cosmology with H$_0$ = 70 km s$^{-1}$ Mpc$^{-1}$, $\Omega_{\rm{M}}$ = 0.3, and $\Omega_{\Lambda}$ = 0.7.

\section{The CEREAL sample}\label{sec:sample}

The CEREAL sample is comprised of two subsamples at similar redshifts but covering different mass ranges. The clusters are selected in mass-redshift space using Sunyaev-Zel'dovich measurements from the \textit{Planck} 2nd SZ survey \citep{2016A&A...594A..27P} and followed up in the X-ray with \textit{Chandra}. While the selection of these clusters in mass-redshift space was based on the originally-published masses \citep{2016A&A...594A..27P}, we utilize updated ``de-biased'' masses from \cite{2022ApJ...934..129S} in the analyses presented in \S\ref{sec:ccresults} and \S\ref{sec:profresults} of this paper. Specifically, we apply a correction factor of $\log_{10} M_{500,\mathrm{true}} = -3.18 + 1.22\log_{10} M_{500,\mathrm{PSZ}}$, where M$_{500,\mathrm{PSZ}}$ is the originally-published mass \citep{2016A&A...594A..27P}. We note that this correction results in a shift in mass of no more than 0.1 dex over the range of cluster masses probed by CEREAL. We will highlight the important features of the CEREAL sample selection and observational follow-up here; for a full description, motivation, and observation procedure, we refer to Paper I.

The high-mass sample includes 108 clusters with $0.15<z<0.25$ and M$_{500} = 4.5-10.0\times10^{14}\,M_{\odot}$, corresponding to present-day masses of $6-12\times10^{14}\,M_{\odot}$ based on \cite{2010MNRAS.406.2267F} (i.e., the masses of a Perseus-like and Coma-like cluster, respectively). Of these, 61 clusters had sufficient archival data available, and we obtained short (5-12 ks) new exposures with the ACIS-I instrument for the remaining 47 clusters. The exposure length was determined such that each cluster should have at least 2000 counts in the full energy band.

The low-mass samples includes a further 63 clusters at $0.085<z<0.125$ and M$_{500} = 2.0-4.5\times10^{14}\,M_{\odot}$. This lower bound corresponds to a present-day mass of roughly that of the Virgo cluster ($\sim2.2 \times 10^{14}\,M_{\odot}$). We used archival observations of 19 of these clusters and obtained new data for 44 of them. We note that the difference in time between the median redshifts of the high-mass and low-mass samples ($z=0.2$ and $z=0.105$, respectively) is $\sim1$ Gyr, which is greater than the crossing time for these clusters, so the subsamples should not be in significantly different evolutionary states. In these shallow \textit{Chandra} observations, which aim to gather 2000 X-ray photons, we do not detect PSZ2G127.71-69.55 or PSZ2G255.07+54.84. These two systems may be noise in the \textit{Planck} SZ maps, or they may be bona fide clusters that are highly under-luminous in the X-ray \citep[e.g.,][]{2019A&A...630A..78A}. We remove these two systems from the sample. In addition, for the purposes of this analysis, we did not obtain sufficient signal-to-noise (S/N) for PSZ2G146.00-49.45, so we exclude it here, leaving us with 60 total low-mass clusters. All \textit{Chandra} observations used for this work can be found in the Chandra Data Collection (CDC) 482 (\dataset[DOI: 10.25574/cdc.482]{https://doi.org/10.25574/cdc.482}).

\section{Methods}

The preliminary data processing is handled by standard tools provided in version 4.17 of the Chandra Interactive Analysis of Observations (CIAO) software package, making use of version 4.12 of the CALDB calibration files \citep{2006SPIE.6270E..1VF}. A brief summary of the analysis steps is as follows:
\begin{enumerate}
    \item Download all available observations. Process data to handle lightcurve flares, point sources, and background. Identify cluster centers. See \S\ref{sec:dataprocessing}.
    \item Extract finely-binned spectra in annuli described by Equation \ref{eq:radii} and coarsely-binned spectra in annuli such that each bin has the lesser of 500 counts or 1/3 of the total counts. See \S\ref{sec:spectralextraction}.
    \item Fit for the temperature, metallicity, and normalization in the coarsely-binned spectra using Xspec, and then fit the coarsely-binned spectral profiles with a simple temperature and metallicity model to obtain a rough estimate of the temperature and metallicity as a function of radius. Fit for the normalization only in the finely-binned spectra using Xspec, freezing the metallicity and temperature to the interpolated values, producing an emission measure profile. See \S\ref{sec:spectralfitting}.
    \item Project a 3D density profile along the line of sight and fit to the emission measure profile, yielding a spherically-symmetric model for the 3D density profile. Use the 3D density profile to project a 3D model for the temperature along the line of sight, weighting by the emission measure-weighted temperature. Fit this projected model to the coarsely-binned temperature data points, yielding a spherically-symmetric model for the 3D temperature profile. See \S\ref{sec:profs}.
    \item Use 3D density and temperature profiles to derive entropy, cooling time, and pressure profiles. See \S\ref{sec:derivedprofs}.
\end{enumerate}

\noindent Below, we discuss each of these steps in more detail.

\subsection{Data processing}\label{sec:dataprocessing}

All available \textit{Chandra} ACIS-I data for each cluster are downloaded and reprocessed using \texttt{chandra\_repro}\footnote{\url{https://cxc.cfa.harvard.edu/ciao/ahelp/chandra_repro.html}} with the \texttt{check\_vf\_pha} flag. We use the \texttt{deflare}\footnote{\url{https://cxc.cfa.harvard.edu/ciao/ahelp/deflare.html}} routine to identify and remove any sections of the data containing flares at $>2.5\sigma$. We then apply energy cuts restricting our analysis to the 0.5-7 keV band where \textit{Chandra} is most sensitive and, if applicable, reproject and merge the exposure-corrected images for all observations for each cluster for the purposes of point source masking and centering. We identify point sources using the \texttt{wavdetect} routine from the ZHTOOLS package (based on \citealt{1998ApJ...502..558V}). We then employ a manual step where we define an on-chip background region far from the cluster (beyond $R_{500}$) and select the cluster center to be used for the analysis. In nearly all cases, we use the X-ray peak of the image, which is identified using \texttt{dmstat}\footnote{\url{https://cxc.cfa.harvard.edu/ciao/ahelp/dmstat.html}} on a 15$\sigma$ smoothed image of the cluster. However, for the following diffuse clusters for which the X-ray peak is not consistent with the large-scale centroid of the emission, we instead use the centroid as identified by \texttt{dmstat}: PSZ2G127.44-34.74, PSZ2G166.62+42.13, PSZ2G200.95-28.16, PSZ2G219.88+22.83, PSZ2G028.63+50.15, PSZ2G059.72-46.21, PSZ2G091.40-51.01, and PSZ2G283.91+73.87. Finally, we use the \texttt{blanksky}\footnote{\url{https://cxc.cfa.harvard.edu/ciao/ahelp/blanksky.html}} script to retrieve the relevant particle background from the stowed background files.

\subsection{Spectral extraction}\label{sec:spectralextraction}

For the density profiles, we define 15 radial bins extending out to $R_{500}$ with outer radii given by
\begin{equation}\label{eq:radii}
    r_i = 1.5~R_{500} \left( \frac{i}{20} \right)^{1.5}~;~i=1,...,15
\end{equation}
similar to the procedure followed in \cite{2013ApJ...774...23M}. If the central bin has no counts for at least one of the observations, all outer radii are increased one pixel at a time until the central bin is no longer empty for any observation. Note that these bins were defined using $R_{500}$ values calculated from the originally-published masses from \cite{2016A&A...594A..27P}, before the de-biasing was applied, but this does not affect the subsequent analysis. We then use \texttt{specextract}\footnote{\url{https://cxc.cfa.harvard.edu/ciao/ahelp/specextract.html}} to extract a spectrum from each bin, providing the blanksky files to be used as background.

Constraining the temperature (which is effectively the spectral shape) requires significantly more signal than constraining the density (which is effectively the spectral normalization), so we define a set of coarser, high signal-to-noise bins for this portion of the analysis. The bins are concentric annuli such that each contains at least 500 counts. We set a minimum of 3 bins. If a cluster uses this minimum number of bins, we space them such that each contains roughly $1/3$ of the counts. Otherwise, the radii are determined by using \texttt{dmextract}\footnote{\url{https://cxc.cfa.harvard.edu/ciao/ahelp/dmextract.html}} to check the number of background-subtracted counts in each of the density annuli, starting from the center, and defining the outer radius of a new temperature annulus each time a multiple of 500 counts is reached. Again, we use \texttt{specextract} along with the blanksky background to extract a spectrum from each bin.

Finally, we use \texttt{specextract} to extract a spectrum for the local astrophysical background from the hand-defined on-chip background region. We also extract a ``global'' spectrum containing the cluster emission out to $0.5 \times R_{500}$ from each observation for a given cluster and use \texttt{combine\_spectra}\footnote{\url{https://cxc.cfa.harvard.edu/ciao/ahelp/combine_spectra.html}} to sum spectra from separate observations.

\subsection{Spectral fitting}\label{sec:spectralfitting}

The spectra are fit with a combination of models provided in the Xspec fitting package within the NASA HEASARC software,\footnote{\url{https://heasarc.gsfc.nasa.gov/docs/software/xspec/manual/Models.html}} namely the Astrophysical Plasma Emission Code emission spectrum model (\texttt{apec}) and the photoelectric absorption model (\texttt{phabs}), as well as powerlaw (\texttt{pow}) models. All spectral fitting uses \texttt{lstat} statistics\footnote{\url{https://heasarc.gsfc.nasa.gov/docs/software/xspec/manual/XSappendixStatistics.html}}.

First, we obtain the Galactic column density using the method described in \cite{2013MNRAS.431..394W}. Specifically, we use the weighted mean of all of the values in the dust maps within 1$^\circ$ of the cluster center, where the weighting is the inverse of the distance from the center. In all of the following spectral fitting, we take the column densities to be fixed to these values and the redshifts to be fixed to the \textit{Planck} values.

Next, we fit the background spectrum with \texttt{phabs(pow)+apec} to model the local astrophysical background in the region of the observation. These models are meant to describe the unresolved point sources that comprise the cosmic X-ray background (\texttt{pow}) and the diffuse soft X-ray emission from the Galactic hot halo at 0.18 keV (\texttt{apec}). We fit only for the normalizations of the \texttt{pow} and \texttt{apec} models as well as the slope of the \texttt{pow} model. We use these parameters going forward to capture the background contribution when fitting for temperature and emission measure.

We then fit the temperature spectra from each observation jointly for each radial bin using \texttt{(phabs*apec) + (phabs(pow)+apec)}, where the first \texttt{phabs} model represents the absorption along the line of sight, the first \texttt{apec} model represents the cluster emission, and the entire second piece represents the background (as described above). We fit only for the temperature, metallicity, and normalization of the first \texttt{apec} model.

Before fitting the finely-binned data for the density profiles, we first perform a preliminary fit to the radial temperature and metallicity profiles to use as constraints for the density profile fit. We fit the temperature (ignoring projection effects) to a profile given by
\begin{equation}\label{eq:kTprof}
    T=T_0\frac{(r/r_\mathrm{cool})^{a_\mathrm{cool}}+T_\mathrm{min}/T_0}{(r/r_\mathrm{cool})^{a_\mathrm{cool}}+1}\frac{(r/r_t)^{-a}}{(1+(r/r_t)^b)^{c/b}},
\end{equation}
as in \cite{2006ApJ...640..691V}. We fit the metallicity to a profile given by
\begin{equation}
    Z(r) = c_1 + \frac{c_2}{\sqrt{2\pi\sigma^2}}e^{-r^2/2} + c_3 \log_{10}{r}
\end{equation}
to capture the general behavior (i.e. central peak, outer slope). We note that this profile is used only to interpolate our metallicity measurements, and \cite{2014ApJ...794...67M} demonstrated that the form of the equation used has little effect on the obtained density and temperature profiles. We use these fits to interpolate estimates of the temperature and metallicity for each finely-spaced density bin and freeze these values during the fitting. We then fit, in the finely-binned annuli, only for the normalization of the \texttt{apec} model to obtain the emission measure profile.

\subsection{Thermodynamic profile fitting}\label{sec:profs}

For each cluster, we model the density and temperature profiles using analytic models that are first projected along the line of sight. All profile fitting takes into account the errors from the spectral fits, which we use to perform 100 bootstrap fits for each profile, providing an assessment of the profile uncertainty.

We obtain a three-dimensional density profile from the emission measure profile as demonstrated in \cite{2006ApJ...640..691V}. The X-ray emission measure, which is constrained via the normalization of the \texttt{apec} model, is equal to $\int n_\mathrm{e} n_\mathrm{p} dl$, where $n_\mathrm{e}$ is the electron density and $n_\mathrm{p}$ is the proton density. We fit the emission measure profiles using a simplified version of the model from \cite{2006ApJ...640..691V},
\begin{equation}\label{eq:dens}
    \begin{aligned}
        n_p n_e = &n_0^2 \frac{(r/r_c)^{-\alpha}}{(1+(r/r_c)^2)^{3\beta-\alpha/2}} \frac{1}{(1 + (r/r_s)^3)^{\epsilon/3}}\\
        &+\frac{n_{02}^2}{(1+(r/r_{c2})^2)^3},
    \end{aligned}
\end{equation}
projected along the line of sight and along each radial bin. For clusters in which there are very few counts in the innermost bins, we assume a flat inner slope. We fit for the normalizations ($n_0$ and $n_{02}$), as well as the scale radii ($r_c$, $r_s$, and $r_{c2}$) and the various slopes ($\alpha$, $\beta$, and $\epsilon$). Following \cite{2006ApJ...640..691V}, we freeze the slope of the second (core) component to 1. We assume a completely ionized plasma where $n_\mathrm{e}=1.199 n_\mathrm{p}$. This allows us to back out the parameters of the three-dimensional electron density profile.

Once we have a spherically-symmetric 3D model for the density profile, we model the temperature profile, now including projection. We fit the temperature as a function of radius using Equation \ref{eq:kTprof} and project along the line of sight and along each radial bin, weighting by $n_e^2~T^{-0.75}$ following \cite{2006ApJ...640..710V}. Since many of the CEREAL observations do not have sufficiently deep data to constrain a model with 8 free parameters, we freeze parameters based on the number of temperature bins. Specifically, we only allow N-2 free parameters, where N is the number of spectroscopic temperature bins, freezing parameters in the following order, from first frozen to last: $b$, $c$, $a$, $a_\mathrm{cool}$, $r_t$, $r_\mathrm{cool}$, $T_\mathrm{min}/T_0$. We freeze parameters to their values in the best-fit average temperature profile from \cite{2006ApJ...640..691V}. For clusters with the minimum number of 3 temperature bins, we allow 2 free parameters---the normalization $T_0$ and the ratio $T_\mathrm{min}/T_0$---so that we can capture the overall temperature of the cluster as well as any central temperature drop, which is indicative of a cool core. We investigate the impacts of this choice on the derivation of the average thermodynamic profiles in \S6.1. All best-fit parameters for the density and temperature profiles are listed in Tables \ref{tab:longdensitytable} and \ref{tab:longkTtable}, respectively.

\subsection{Derived thermodynamic profiles}\label{sec:derivedprofs}

We use the definition of the ``pseudo-entropy’’ from \cite{2009ApJS..182...12C}: $K(r)=kT(r)n_e(r)^{-2/3}$. This is calculated directly for each cluster using the deprojected density and deprojected temperature profiles found previously. The cooling time of the hot ICM, which turns out to track the entropy quite closely, is given in \cite{2010A&A...513A..37H} by
\begin{equation}
    t_\mathrm{cool} = \frac{3(n_e+n_i)kT}{2n_en_p\Lambda(T,Z)},
\end{equation}
where $n_i$ is the total ion density, $n_i = (n_e + n_p)/2$, $\Lambda(T,Z)$ is the cooling function, and the factor of 3/2 assumes isochoric cooling. We compute $\Lambda(T,Z)$, which is normalized to the $n_e n_p$ emission measure, directly using an \texttt{apec} emission model with the solar abundance table of \cite{1989GeCoA..53..197A}. We take the ratio of the flux to the normalization for an unabsorbed model at $z=0$ with unit normalization, so that $\Lambda = 10^{-14} F$, where $F$ is the model flux in the 0.01--100~keV band (which is effectively bolometric).

Following \cite{2010A&A...517A..92A} and \cite{2013A&A...550A.131P}, we compute the pressure as $P(r)=kT(r)n_e(r)$. All pressure profiles are scaled by the characteristic pressure
\begin{align}
    P_{500} &= 1.65 \times 10^{-3} ~ h(z)^{8/3} \\\\ &\times \left[ \frac{M_{500}}{3 \times 10^{14} ~ h_{70}^{-1}~ M_\odot} \right] ^{2/3} h_{70}^2 ~ \mathrm{keV~cm^{-3}}
\end{align}
as given in \cite{2010A&A...517A..92A}. As described in \S\ref{sec:sample}, the mass values here are derived from the $Y_{SZ}-M_{500}$ relation used in \cite{2016A&A...594A..27P}, but corrected or ``de-biased'' following \cite{2022ApJ...934..129S}. Entropy, cooling time, and pressure profiles are computed from the analytic temperature and density models---which are defined for all radii---but are evaluated at the locations of the radial bins used for the extraction of the emission measure profiles (i.e., the finely binned annuli), since this is where the models are actually constrained.

\section{Thermodynamic Properties of Group and Cluster Cores}\label{sec:ccresults}

The main motivation of this work is to provide a well-selected reference point for future evolutionary studies. One target of such studies is understanding the onset and evolution of AGN feedback in cluster cores as a mechanism for counteracting gas cooling. As such, the first set of results of this work focuses on the distributions of core properties in low-mass clusters (groups) and high-mass clusters.

\subsection{CEREAL cool core fraction}

\begin{figure}[t!]
\includegraphics[width=\linewidth]{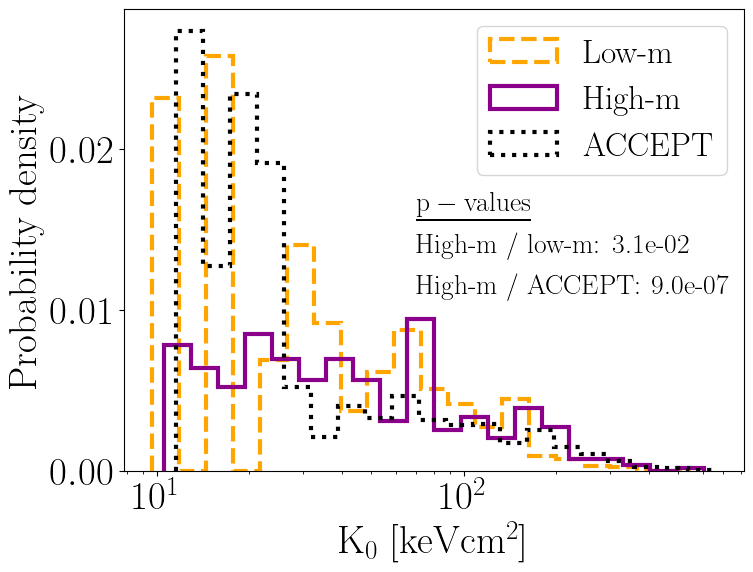}
\caption{The distributions of central entropy values for the CEREAL subsamples and the \textit{ACCEPT} sample from \cite{2009ApJS..182...12C}. The p-values come from KS tests and represent the probabilities of accepting the null hypothesis that the distributions represent the same underlying cluster population. They indicate a highly significant difference between the high-mass CEREAL clusters and the \textit{ACCEPT} clusters and a marginally significant difference between the two CEREAL subsamples.
\label{fig:K0hist}}
\end{figure}

\begin{figure}[t]
\includegraphics[width=0.9\linewidth]{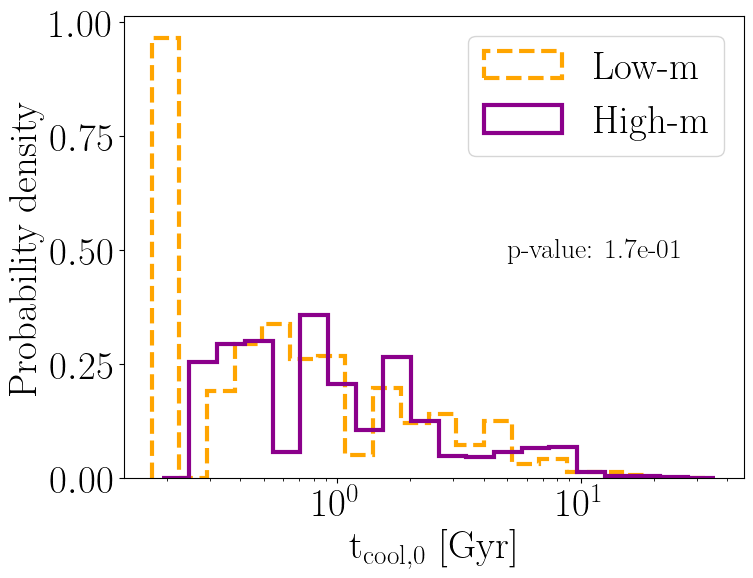}
\caption{The distributions of central cooling time values for the CEREAL subsamples. The p-value comes from a KS test and represents the probability of accepting the null hypothesis that the distributions represent the same underlying cluster population. Since $p>0.05$, the two distributions are consistent.
\label{fig:CCThist}}
\end{figure}

X-ray follow-up of other SZ-selected samples by \cite{2017MNRAS.468.1917R} and  \cite{2017ApJ...843...76A, 2021ApJ...914...58A} has highlighted that SZ-selected clusters contain fewer cool cores than comparable X-ray-selected samples. In Paper I, we found this to hold true for the CEREAL sample using the surface brightness concentration parameter, which is simple to apply in an imaging analysis. However, thermodynamic profiles provide more insight into the properties of the ICM in cluster cores, allowing us to do a more careful analysis of the cool core fraction.

We consider a number of measurements used to delineate cool core systems, namely central entropy, central cooling time, and central ICM density. We define central entropy, $K_0$, as in \cite{2010A&A...513A..37H}, where we take the temperature to be the value derived from spectral fitting in the innermost bin and the density to be the best-fit density profile evaluated at 0.004$\times R_{500}$. We similarly define central cooling time $t_\mathrm{cool,0}$ to be the cooling time evaluated using these same temperature and density values plus the metallicity value derived from spectral fitting in the innermost bin, and we take this density at 0.004$\times R_{500}$ to be the central density $n_{e,0}$. Note that here---and for the remainder of this paper---the $R_{500}$ values used are derived from the de-biased masses \citep{2022ApJ...934..129S}. This correction corresponds to, on average, a 4\% change in $R_{500}$ over the values published by the Planck Collaboration \citep{2016A&A...594A..27P}.

The distributions of central entropy values for the high-mass and low-mass CEREAL cluster samples are shown in Figure \ref{fig:K0hist}. The p-values reflect the results of using Kolmogorov-Smirnov (KS) tests to examine the null hypothesis that the distributions represent the same underlying cluster population. They indicate a significant ($p \ll 0.05$) difference between the CEREAL high-mass subsample and the clusters from the \textit{Archive of Chandra Cluster Entropy Profile Tables (ACCEPT)} sample \citep{2009ApJS..182...12C}. They support a marginally statistically significant ($p\sim0.05$) difference between the CEREAL subsamples. Likewise, Figure \ref{fig:CCThist} shows the distributions of central cooling time values for the CEREAL subsamples. Here, we see no statistically significant difference between the two.

We motivate our choice of threshold between cool cores and non-cool cores based on work by \cite{2008ApJ...683L.107C}, who found that \textit{only} clusters with central entropy $K_0<30$ keV~cm$^2$ harbored star-forming central galaxies and radio-loud AGN. Based on this threshold, there are 14 cool cores in the high-mass subsample for a cool core fraction of $0.12^{+0.03}_{-0.03}$ and 13 cool cores in the low-mass subsample for a cool-core fraction of $0.20^{+0.06}_{-0.05}$. These 68\% confidence intervals take into account both measurement uncertainty and errors resulting from binomial statistics according to the bootstrapping procedure described in Paper I.

In Paper I, we found no significant evidence for dependence of the cool core fraction on cluster mass. The cool core fractions that we compute here for the two CEREAL mass subsamples on the basis of $K_0$ are consistent with each other within error. They are also roughly consistent with the fractions that we previously computed using $c_\mathrm{SB}$, although the fraction for the low-mass sample is slightly higher using this metric. Further, neither Figure \ref{fig:K0hist} nor Figure \ref{fig:CCThist} show evidence for a highly statistically significant difference between the distributions of central entropy values or central cooling time values for the two subsamples. Therefore, we maintain that there is not strong support for a difference in the cool core fraction for low-mass versus high-mass galaxy clusters, at least for the mass and redshift range probed here.

As discussed in Paper I, this lack of mass dependence of the cool-core fraction is in tension with the results obtained from the Magneticum simulations described in \cite{2025A&A...694A.232G}. However, the previous results relied upon morphological indicators, whereas the simulation study used a thermodynamic analysis; we can now present a more accurate comparison. \cite{2025A&A...694A.232G} calculates a temperature ratio $T_\mathrm{ratio,500}$ between the emission-weighted average temperature for the entire cluster out to $R_{500}$ and the emission-weighted temperature for an annular core-excised region spanning $0.15R_{500}-R_{500}$. They define a cool-core as a cluster with $T_\mathrm{ratio,500}<1$. For comparative purposes, we reproject our three-dimensional temperature and density profiles over the corresponding radial regions as well as along the line of sight and use the resulting emission-weighted average temperatures to calculate comparable cool-core fractions. Doing so, we estimate a cool-core fraction of $\sim18-31\%$ (with 68\% confidence) for groups (compared to $\sim35\%$ from simulations) and $\sim19-28\%$ for clusters (compared to $\sim20\%$ from simulations). Therefore, we still see disagreement between the CEREAL sample observations and simulations, observing no strong trend of the cool-core fraction with mass using this metric.

For an additional simulation reference point, we compare to cool-core fractions calculated for the IllustrisTNG simulations using data from \cite{2018MNRAS.481.1809B}. In particular, they provide a cool-core fraction calculated using $K_0<30$  keV~cm$^2$, facilitating a direct comparison. They report an overall fraction of $18\pm2\%$, which agrees with our finding of $27/168\simeq16\%$ for the combined CEREAL sample. However, they find a weak trend of the central entropy which corresponds to a decrease in the cool-core fraction with mass, whereas our fractions are consistent within error between the low-mass and high-mass subsamples.

When computing the cool core fraction in the same way, combining clusters of all masses, we find excellent agreement between the cool-core fraction observed in CEREAL clusters and those found in simulations \citep{2018MNRAS.481.1809B, 2025A&A...694A.232G}. On the other hand, the cool-core fraction in lower-mass groups is in significant tension between observations and simulations; simulations \citep{2018MNRAS.481.1809B, 2025A&A...694A.232G} find that cool-cores are a factor of $\sim$2 more common in groups than in clusters, while we find that the fraction is consistent between groups and clusters. This work highlights that, while significant progress has been made in improving AGN feedback prescriptions to reproduce realistic cluster cores, there is work yet to be done on modeling lower-mass halos. These systems are particularly sensitive to the strength of AGN feedback given their relatively shallow potential wells. \cite{2018MNRAS.481.1809B} note that work is ongoing to improve the gas physics incorporated in simulations. We emphasize that these changes would need to preferentially suppress cooling in lower-mass halos to reconcile theory and observations.

Consistent with our findings in Paper I, and other works \citep[e.g.,][]{2011A&A...526A..79E, 2017MNRAS.468.1917R, 2017ApJ...843...76A}, we find here that SZ-selected clusters are less likely to host cool-cores than X-ray-selected clusters. This result is independent of the method used to identify cool-cores and is due to the X-ray flux depending on the square of the density, \textit{not} due to a higher rate of heating in SZ-selected clusters. As Figures \ref{fig:K0hist} and \ref{fig:CCThist} show, the full range of central entropy (or cooling time) is probed by both selections. To confirm this, we filter both the high-mass CEREAL and \textit{ACCEPT} samples to contain only the non-cool-cores ($K_0>30$ keV~cm$^2$) and run a KS test on the resulting distributions. The p-value ($p\sim0.28$)  indicates that they are consistent, suggesting that the underlying populations probed by SZ-selected and X-ray-selected samples are the same, and cool-cores are simply over-represented in X-ray-selected samples.

\subsection{Cool core metrics}\label{sec:ccmetrics}

\begin{figure*}
    \centering
    \includegraphics[width=0.9\linewidth]{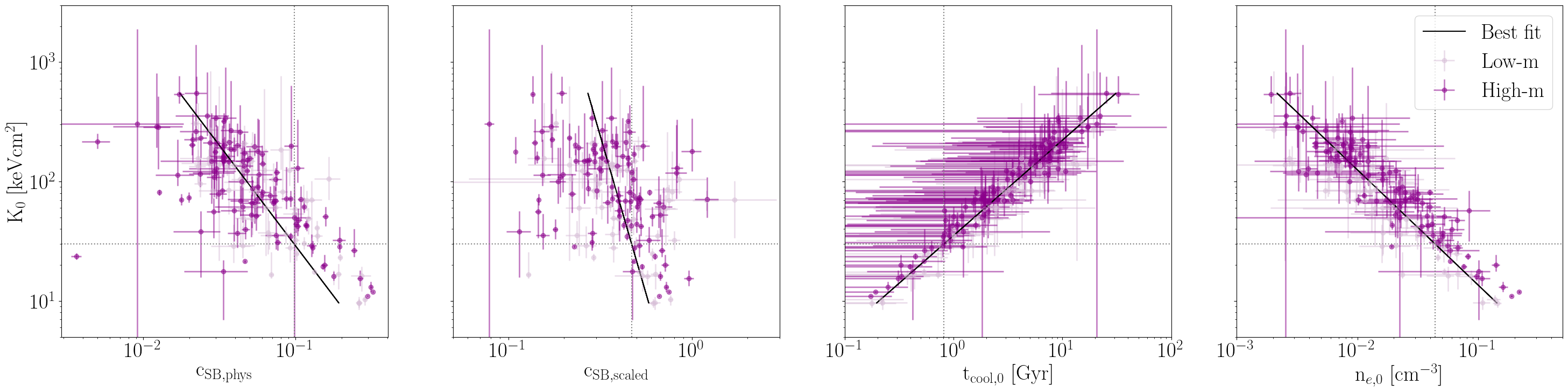}
    \caption{Central entropy ($K_0$) for all CEREAL clusters plotted against (i) the surface brightness concentration calculated using 40 and 400 kpc apertures (ii) the surface brightness concentration calculated using 0.15$R_{500}$ and $R_{500}$ apertures (iii) the central cooling time $t_\mathrm{cool,0}$ and (iv) the central density $n_{e,0}$. The black lines represent the best-fit relations between $K_0$ and each other cool core metric for the entire sample, and the dashed lines represent the thresholds for cool cores defined by $K_0 < 30$ keV~cm$^2$. The relevant fit parameters and equivalent thresholds are given in Table \ref{tab:ccmetrics}.}
    \label{fig:K0compare}
\end{figure*}

\begin{table}
    \centering
    \begin{tabular}{c|c|c|c|c}
        Metric & $a$ & $b$ & Threshold & r-value \\ \hline
        c$_\mathrm{SB,phys}$ & -0.594 & -0.132 & 0.098 & -0.679 \\
        c$_\mathrm{SB,scaled}$ & -0.189 & -0.050 & 0.469 & -0.232\\
        t$_\mathrm{cool,0}$ & 1.252 & -1.939 & 0.814 & 0.964\\
        n$_\mathrm{e,0}$ & -1.035 & 0.171 & 0.044 & -0.886\\
        c$_\mathrm{SB,hybrid}$ & -0.637 & -0.081 & 0.095 & -0.681\\
    \end{tabular}
    \caption{The best-fit parameters relating central entropy $K_0$ to various cool-core metrics in the form $\log_{10} y = a \log_{10} K_0 + b$, where y is the metric of interest. The surface brightness concentrations (described in \S\ref{sec:ccresults}) are dimensionless, central cooling time $t_\mathrm{cool,0}$ is measured in Gyr and central density $n_{e,0}$ is measured in cm$^{-3}$. The ``threshold'' column shows the value which is equivalent to $K_0=30$ keV~cm$^2$ according to these fits. The last column gives the Pearson's correlation coefficient relating $K_0$ to the given metric.}
    \label{tab:ccmetrics}
\end{table}

Several works \citep[e.g.,][]{2010A&A...513A..37H, 2015MNRAS.449..199M} have demonstrated the correlation between different metrics used to distinguish cool cores and non-cool cores. Here, we use the CEREAL sample to assess the correlation between central entropy and the surface brightness concentration, central cooling time, and central density. In particular, the concentration and central density have been used for identifying cool cores in high-redshift clusters where the signal-to-noise ratio is too low to constrain the central temperature \citep[e.g.,][]{2012ApJ...761..183S, 2013ApJ...774...23M, 2021ApJ...918...43R}. The surface brightness concentration values were previously computed for all CEREAL clusters in Paper I using two different definitions; $c_\mathrm{SB,phys}$ takes the ratio of background-subtracted fluxes in two apertures of sizes 40 and 400 kpc in radius as in \cite{2008A&A...483...35S}, whereas $c_\mathrm{SB,scaled}$ uses overdensity radius-based apertures measuring $0.15R_{500}$ and $R_{500}$ as in \cite{2022A&A...665A.117C}. We note that a handful of clusters (7/168) have negative c$_\mathrm{SB,scaled}$ values due to the effects of background subtraction on the flux levels at large radii. These are unphysical and are therefore excluded from this analysis.

For each cool core metric, we fit all data points to the form
\begin{equation}
    \log_{10} y = a \log_{10} \left( \frac{K_0}{\mathrm{keV~cm}^2} \right) + b,
\end{equation}
where $y$ is the metric. These relations are shown in Figure \ref{fig:K0compare}. The values of $a$ and $b$ that describe the best-fit for each metric, as well as the thresholds which correspond to $K_0=30$ keV~cm$^2$, are summarized in Table \ref{tab:ccmetrics}.

\begin{figure}
    \centering
    \includegraphics[width=0.9\linewidth]{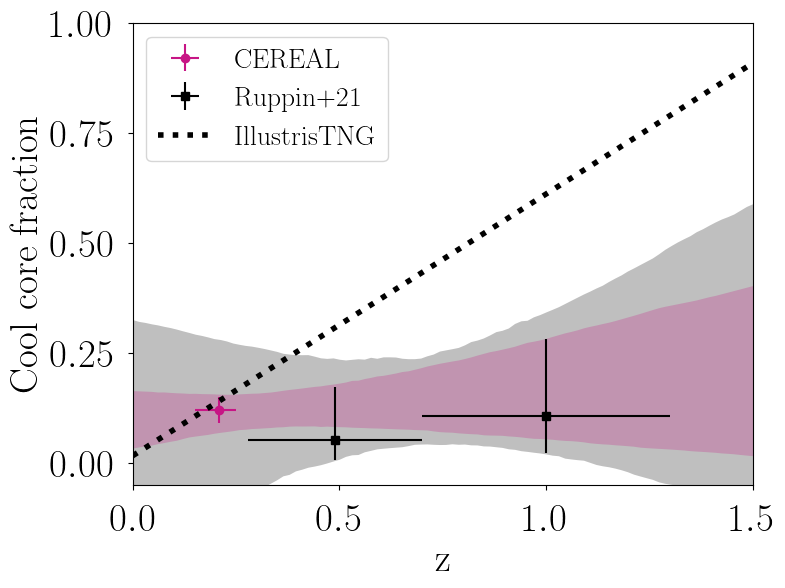}
    \caption{The cool core fraction as a function of redshift, computed using a central density threshold of $n_{e,0}>$ 0.044 cm$^{-3}$ as applied to the CEREAL clusters and the clusters from \cite{2021ApJ...918...43R}. The dotted line shows the slope of the evolution observed in IllustrisTNG for comparison \citep{2018MNRAS.481.1809B}. It has been vertically shifted to agree with the CEREAL data point since the choice of cool core metric and threshold affects the calculation of the cool core fraction identically at all redshifts, and the intention here is to compare the \textit{evolution} rather than the absolute values of the fraction. The horizontal errorbars represent the redshift bins. The vertical errorbars on the former represent 68\% confidence intervals accounting for both measurement uncertainty and errors from binomial statistics, whereas the vertical errorbars on the latter are the 68\% Clopper-Pearson confidence intervals solely reflecting the error from binomial statistics. The shaded regions represent the 68\% confidence intervals for a linear fit to the evolution of the cool core fraction with redshift. The gray shows the fit to only the black data points, whereas the pink incorporates all three points. This figure highlights the utility of the CEREAL sample in anchoring evolutionary studies. Without the pink data point, the constraints on evolution are considerably weaker, though we note that both sets of constraints from observations are inconsistent with the evolution seen in simulations.}
    \label{fig:ccf}
\end{figure}

In this work, we have chosen to use $K_0<30$ keV~cm$^2$ as our definition of a cool core. As discussed above, this was motivated by the finding in \cite{2008ApJ...683L.107C} that this threshold marks a transition above which there is significantly less evidence of AGN feedback in the form of H$\alpha$ emission and radio power detectable from the central galaxy. However, the other metrics examined in Figure \ref{fig:K0compare} are also commonly used to select cool cores. Unsurprisingly, the central cooling time is most strongly correlated with central entropy ($|r| \sim 0.96$), with the $30$ keV~cm$^2$ threshold corresponding to a central cooling time of 0.81 Gyr. The central density is also very strongly correlated ($|r| \sim 0.89$), with the corresponding threshold of 0.044 ~cm$^{-3}$. We note that this threshold is significantly higher than that used by \cite{2021ApJ...918...43R}, who used a threshold of 0.015 cm$^{-3}$ to arrive at a cool core fraction of $\sim$40\%. If, instead, this work had used the more conservative threshold of 0.044 cm$^{-3}$, they would have inferred a cool core fraction of $\sim$7\% for 67 high-redshift clusters, which is much closer to our estimate of 12 $\pm$ 3\% for high-mass, low-redshift clusters. In Figure \ref{fig:ccf}, we show the cool core fraction as a function of redshift using the high-mass CEREAL clusters as well as the clusters from \cite{2021ApJ...918...43R}. The clusters from the latter are roughly representative of the progenitors of the high-mass CEREAL clusters, and we have split them into two redshift bins based on the S/N of the X-ray observations. We have computed the cool core fractions based on a central density threshold of 0.044 cm$^{-3}$, which corresponds to a central entropy of 30\,keV cm$^{2}$. We note that the central density values reported in \cite{2021ApJ...918...43R} correspond to a parameter in their density model rather than the evaluation of the model at a specific radius (e.g., 0.004$\times R_{500}$, as we have used here). We find that the cool-core fraction is consistent with constant across the redshift range covered by these samples. This comparison emphasizes the utility of CEREAL as a low-$z$ anchor for evolutionary studies. The best-fit relation between the cool-core fraction and redshift has a slope of $0.1 \pm 0.28$ without the CEREAL data but $-0.05 \pm 0.12$ with the CEREAL data. We are able to significantly improve the constraints on this evolution without the large investment required to add more data points at higher redshifts. Further, this comparison demonstrates the importance of the choice of cool core metric and threshold in defining the cool core fraction. The trends reported in Table \ref{tab:ccmetrics} should allow for complementary comparisons to be made between samples so that the labels ``cool core’’ and ``non-cool core’’ can be applied consistently for different metrics.

We note that the correlation between $K_0$ and either version of the surface brightness concentration $c_\mathrm{SB}$ is significantly weaker than the correlations with central cooling time and central density. This is unsurprising given that $c_\mathrm{SB}$ is calculated purely using flux images with no spectroscopic information. The advantage of using $c_\mathrm{SB}$ is that it is simple to calculate for large samples, but the values are sensitive to various choices like the sizes of apertures used and the approach to handling background subtraction. In addition, the choice of cutoff value for $c_\mathrm{SB}$ that defines a cool core is not motivated by any physical observation.

\begin{figure}
    \centering
    \includegraphics[width=0.9\linewidth]{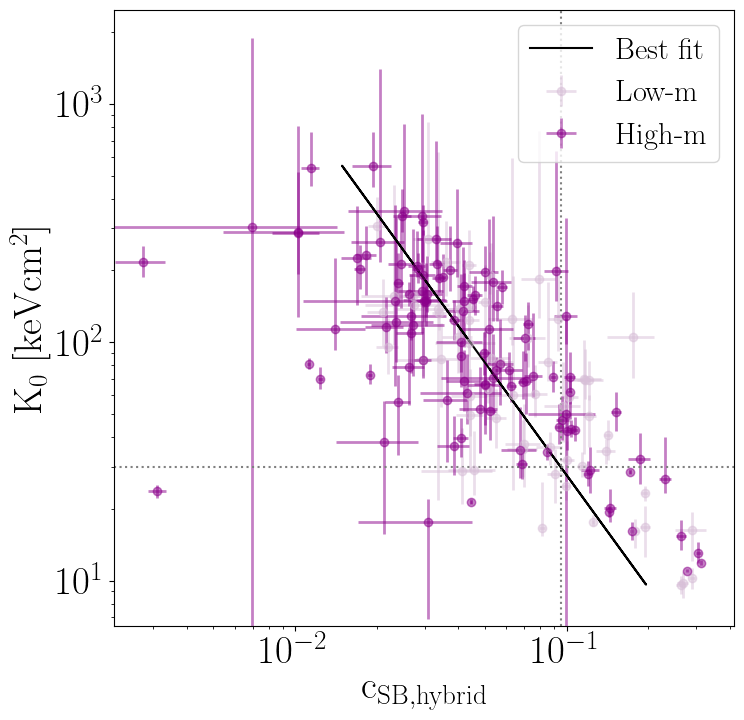}
    \caption{Similar to Figure \ref{fig:K0compare} but with a modified version of the surface brightness concentration which uses apertures that are 40 kpc and $0.4R_{500}$ in size. This metric correlates with $K_0$ similarly to $c_\mathrm{SB,phys}$ with a correlation coefficient of $|r| \sim 0.68$.}
    \label{fig:csbhybrid}
\end{figure}

Further, $c_\mathrm{SB,scaled}$ has a much weaker correlation with $K_0$ than $c_\mathrm{SB,phys}$. This can be interpreted as evidence that cluster cores violate self-similarity, consistent with observations from \cite{2014ApJ...794...67M} and \cite{2021ApJ...910...14G}. In that case, using overdensity-based radii to calculate the concentration might not accurately capture the region of interest. We therefore consider a revised definition of concentration which calculates the ratio of the flux in a physically-defined inner region (40 kpc) to the flux in an overdensity-based larger region ($0.4 R_{500}$). The former focuses on the region where the cooling is most important, whereas the latter captures the cluster behavior in the regime where it is most self-similar. Figure \ref{fig:csbhybrid} demonstrates how this hybrid metric correlates with central entropy; it performs similarly to the $c_\mathrm{SB,phys}$ measurement, which uses 40 kpc and 400 kpc apertures ($|r| \sim 0.68$). It would be interesting to examine whether this holds true for a higher-redshift sample. At the low redshifts of the CEREAL clusters, 400 kpc should fall in the intermediate radial range where clusters tend to obey self-similarity, but this may not be the case for high-$z$ clusters, where 400 kpc lies closer to the cluster outskirts.

\section{Average Thermodynamic Profiles and Deviations from Self Similarity}\label{sec:profresults}

We also consider the full thermodynamic profiles for each cluster and weigh in on the distributions of these profiles in a relatively unbiased sample. As we approach the ability to observe the epoch in which the earliest clusters began to virialize, we are interested in the establishment of self-similar thermodynamic properties as well as phenomena that disrupt self-similarity. By comparing profiles across the mass range covered by the CEREAL sample ($10^{14}-10^{15}~M_\odot$), we can investigate self-similarity at low redshift.

Previous studies have utilized large X-ray-selected samples to study the mean temperature \citep[e.g.,][]{2006ApJ...640..691V}, entropy \citep[e.g.,][]{2009ApJS..182...12C}, and pressure \citep[e.g.,][]{2010A&A...517A..92A} profiles of galaxy clusters. While these studies are likely capturing the true average profile on large scales, they will be biased toward high density and low temperature cores, due to the nature of X-ray selection. The average profiles presented here, by virtue of their selection, are more representative of the true cluster population.

\subsection{Temperature}

\begin{figure*}
    \centering
    \includegraphics[width=0.75\linewidth]{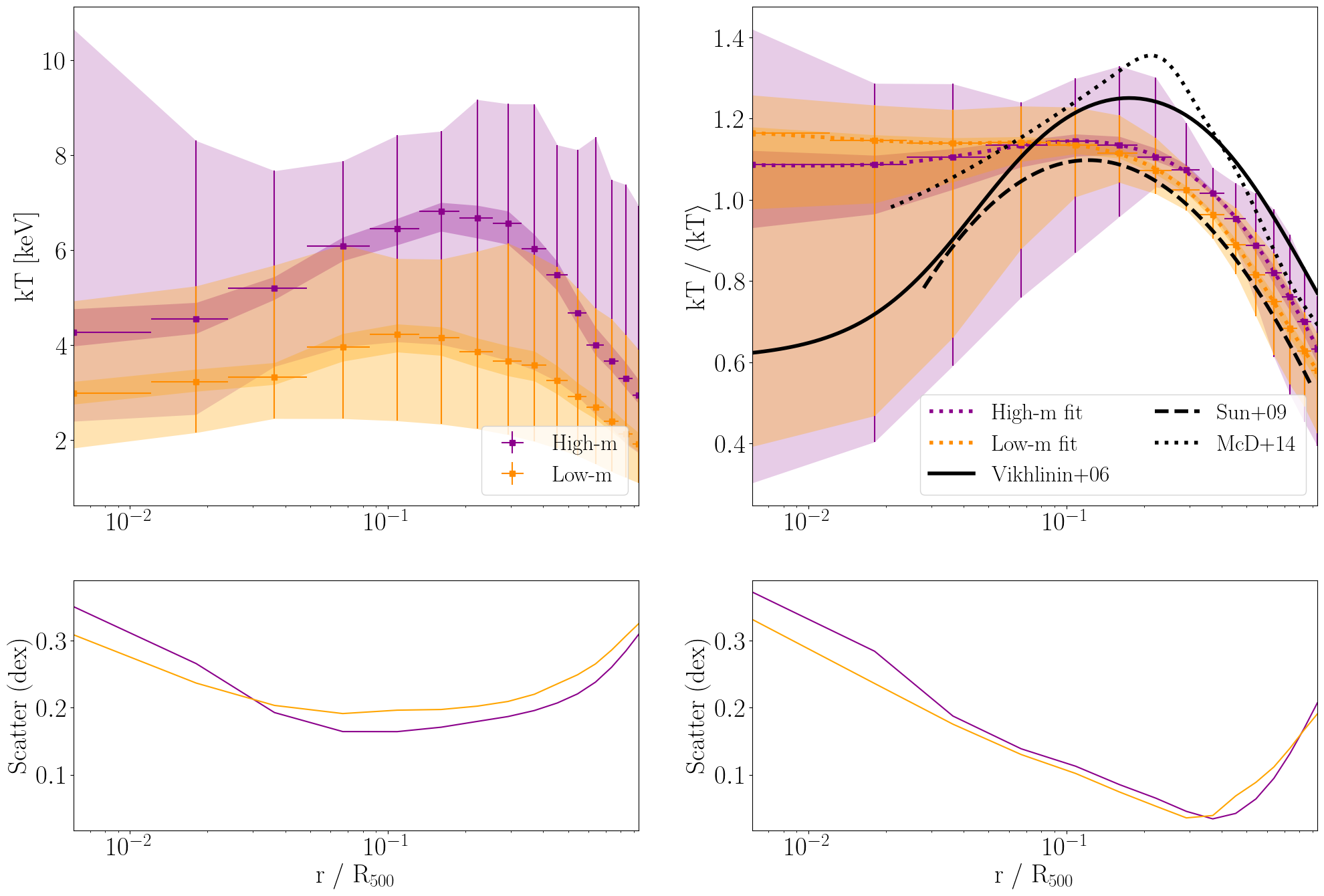}
    \caption{\textit{Top left}: the temperature profiles of the CEREAL subsamples. The data points are found by taking the median of all profiles at each radius. The radial errorbars show the width of the bins used to calculate the density profiles, the lighter error bands are 68\% confidence intervals representing scatter around the median and the darker error bands are the standard error of the mean representing constraining ability that scales with the number of clusters observed. \textit{Top right}: the temperature profiles of the CEREAL subsamples, normalized by the average temperature, with best-fit lines using the form of Equation \ref{eq:kTprof}. Fit parameters are given in Table \ref{tab:kTfit}. The median profiles from \cite{2006ApJ...640..691V} and \cite{2009ApJ...693.1142S} as well as the average profile from \cite{2014ApJ...794...67M} are shown for comparison. Note that the curves for \cite{2009ApJ...693.1142S} and \cite{2014ApJ...794...67M} represent interpolations of the published binned data points which have been lightly smoothed for visualization purposes. \textit{Bottom left}: the scatter of the un-normalized median profiles for each subsample, calculated in log space. \textit{Bottom right}: the scatter of the normalized median profiles for each subsample, calculated in log space.}
    \label{fig:kTprofs}
\end{figure*}

\begin{table*}
    \begin{tabular}{c|c|c|c|c|c|c|c|c}
         &  $T_0$ & $r_t/R_{500}$ & $a$ & $b$ & $c$ & $r_c/R_{500}$ & $a_\mathrm{cool}$ & $T_\mathrm{min}/T_0$ \\ \hline
         Low-mass & 1.126 & 0.459  & 0.015 & 2.402 & 0.832 & 0.058 & 3.342 & 0.969 \\
         High-mass & 1.175 & 0.854 & 0.010 & 1.852 & 1.438 & 0.058 & 1.829 & 0.880 \\
         All & 1.155 & 0.543 & 0.035 & 2.267 & 0.897 & 0.075 & 1.236 & 0.851 \\
         \multicolumn{9}{c}{\makebox[0.75\linewidth]{\leaders\hbox{\kern2pt--\kern2pt}\hfill\kern0pt}} \\
         Vikhlinin & 1.35 & 0.6 & 0.0 & 2.0 & 0.9 & 0.045 & 1.9 & 0.45 \\
    \end{tabular}
    \caption{The best-fit parameters for fitting the median normalized temperature profiles of the CEREAL subsamples to the form of Equation \ref{eq:kTprof}. $T_0$ is dimensionless due to the scaling by the average temperature. The last row gives the best-fit parameters from \cite{2006ApJ...640..691V} for comparison.}
    \label{tab:kTfit}
\end{table*}

Following \cite{2006ApJ...640..691V}, we normalize each measured temperature profile by the core-excised, density-weighted average temperature, T$_{mg}$, which is calculated as
\begin{equation}
    T_{mg} = \frac{\int_{\mathrm{0.15R_{500}}}^{R_{500}} \rho_{\mathrm{gas}}(r)~kT(r) dr}{\int_{\mathrm{0.15R_{500}}}^{R_{500}} \rho_{\mathrm{gas}}(r) dr}.
\end{equation}
We fit the temperature profile from \cite{2006ApJ...640..691V} (given in Equation \ref{eq:kTprof}) to the median normalized profile for each subsample in Figure \ref{fig:kTprofs}. We compare our median temperature profiles to: (i) the median profile for relaxed groups and clusters from \cite{2006ApJ...640..691V}, (ii) the median profile for galaxy groups from \cite{2009ApJ...693.1142S}, and (iii) the average profile for lower-redshift, massive clusters from the South Pole Telescope cluster sample \citep{2014ApJ...794...67M}. These three works all use slightly different definitions of the temperature normalization. If we instead compute our $T_{mg}$ values between 70 kpc and $R_{500}$ as in \cite{2006ApJ...640..691V} and compare them to our original values calculated between $0.15 R_{500}$ and $R_{500}$, we find that the median ratio of these different normalizations is 0.96. The values from \cite{2014ApJ...794...67M} are normalized by $T_\mathrm{spec}$, which is a spectroscopic temperature derived from a fit to the data between $0.15 R_{500}$ and $R_{500}$. It was shown in \cite{2006ApJ...640..691V} that the ratio of $T_\mathrm{spec}$ to $T_{mg}$ when measured in the same radial range is 1.11, which should drive down the average temperature profile from \cite{2014ApJ...794...67M} compared to the median CEREAL profile, though we do not observe that here. Given all of these scalings, we expect $\sim$10\% differences in the normalized temperature profiles between these different studies and ours.

We find that the typical temperature profiles are, on average, lower temperature for the low-mass CEREAL clusters than for the high-mass subsample, which agrees with the $kT_{500} \propto M_{500}^{2/3}$ scaling that we expect \citep{2005RvMP...77..207V}. The median normalized profiles for the low-mass and high-mass subsamples, however, are consistent and are reflective of non-cool-core systems (i.e., isothermal in the core), as we might expect given that cool cores make up $<20\%$ of each of these subsamples. This is in good agreement with our finding that, even if we were to use a cool-core metric which relied only upon temperature, rather than one like $K_0$ which includes density information, we still would not measure a mass dependence in the cool-core fraction, as seen in our comparison to \cite{2025A&A...694A.232G}. The analytic forms of the average temperature profiles are provided in Table \ref{tab:kTfit}, which agree well with those provided by \cite{2006ApJ...640..691V} outside of the core, though this at least partially reflects our use of frozen parameter values for clusters with low S/N. We caution against drawing conclusions about the temperature profile at large radius based on this work. In addition, as noted in \cite{2006ApJ...640..691V}, we emphasize that the individual parameters used in the temperature model are degenerate, and we encourage interpretation of the overall model rather than any individual parameters values.

Generally, the scatter in the temperature profiles as shown in Figure \ref{fig:kTprofs} is largest in cluster cores, where AGN feedback dominates, and it is minimized at $r\sim0.1R_{500}-0.5 R_{500}$, where gravity dominates and background systematics are minimized. At larger radii, the scatter increases again due to uncertainties in the background beginning to dominate. This agrees well with work by \cite{2021ApJ...910...14G}, who find that temperature profiles are self-similar at $r>0.1R_{500}$.

\subsection{Pressure}\label{sec:Presults}

\begin{figure}[tb]
    \centering
    \includegraphics[width=0.9\linewidth]{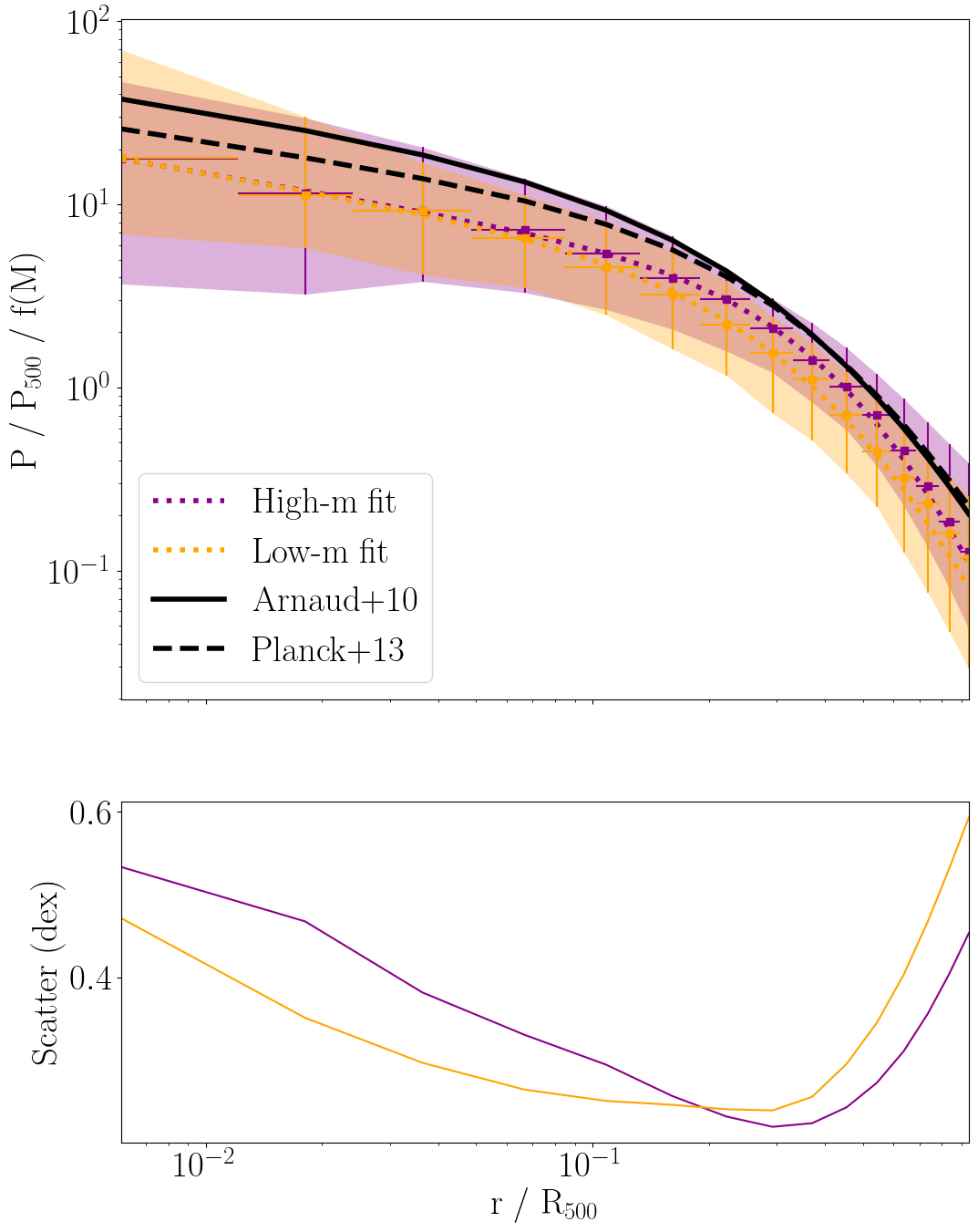}
    \caption{Top panel: The pressure profiles of the CEREAL subsamples, normalized by mass and characteristic pressure, with best-fit lines using the form of Equation \ref{eq:gNFW}. The data points are found by combining the density and temperature profiles for each cluster in a given subsample and taking the median of all profiles at each radius. The radial errorbars show the width of the bins used to calculate the density profiles, and the pressure errorbars represent the 16-84\% confidence intervals calculated in log space. Fit parameters are given in Table \ref{tab:gnfwfit}. The average profiles from \cite{2010A&A...517A..92A} and \cite{2013A&A...550A.131P} are shown for comparison. Bottom panel: The scatter of the profiles for each subsample in log space.}
    \label{fig:Pprofs}
\end{figure}

\begin{table*}
    \begin{tabular}{c|c|c|c|c|c} 
         &  P$_{500}$ &  c$_{500}$ &  $\gamma$ & $\alpha$ & $\beta$ \\ \hline
         Low-mass & 3.325 $\pm$ 0.280 & 1.494 $\pm$ 0.353 & 0.357 $\pm$ 0.026 & 1.359 $\pm$ 0.229 & 5.49 \\
         High-mass & 3.275 $\pm$ 0.158 & 1.568 $\pm$ 0.222 & 0.363 $\pm$ 0.013 & 1.703 $\pm$ 0.207 & 5.49 \\
         All & 3.261 $\pm$ 0.176 & 1.597 $\pm$ 0.252 & 0.366 $\pm$ 0.015 & 1.614 $\pm$ 0.209 & 5.49 \\
         \multicolumn{6}{c}{\makebox[0.75\linewidth]{\leaders\hbox{\kern2pt--\kern2pt}\hfill\kern0pt}} \\
         \textit{Planck} & $6.41^{+3.42}_{-1.67}$ & $1.81^{+1.09}_{-1.10}$ & $0.31$ & $1.33^{+1.41}_{-0.45}$ & $4.13^{+3.95}_{-0.82}$ \\
    \end{tabular}
    \caption{The parameters from fitting the median pressure profiles of the low-mass subsample, high-mass subsample, and overall CEREAL sample to a gNFW profile given by Equation \ref{eq:gNFW}. Here, $\beta$ has been fixed to 5.49 since we do not have sufficient data beyond $R_{500}$ to constrain it. The errors quoted here are 1$\sigma$ errors reflecting the uncertainty in the fit and do not incorporate any measurement error. For comparison, the last line gives the best-fit parameters from \cite{2013A&A...550A.131P} with 68\% confidence intervals estimated based on their Figure 5.
    \label{tab:gnfwfit}}
\end{table*}

We calculate a pressure profile for each cluster which is normalized by $P_{500}$. We then take the median normalized pressure profile for each subsample (see Figure \ref{fig:Pprofs}) and fit to these data a generalized Navarro-Frenk-White (gNFW) profile given by
\begin{equation}\label{eq:gNFW}
    P(x) = \frac{P_0}{(c_{500}x)^\gamma [1+(c_{500}x)^\alpha]^{(\beta - \gamma)/\alpha}},
\end{equation}
where $x=r/R_{500},$ $P_0$ is the normalization, $c_{500}=\frac{R_{500}}{r_s}$ for scale radius $r_s$, and $\gamma$, $\alpha$, and $\beta$ are the inner, intermediate, and outer slope, respectively. Motivated by \cite{2010A&A...517A..92A}, we fix $\beta$ to 5.49 because it is unconstrained within $R_{500}$, and we scale by a radially-dependent mass factor $f(M_{500})=\left( \frac{M_{500}}{3 \times 10^{14}~M_\odot} \right)^{\alpha(x)}$, where $\alpha (x)=0.22-0.22\frac{(x/0.5)^3}{1+(x/0.5)^3}$ for $x=r/R_{500}$. This mass dependence was empirically motivated based on a quadratic fit to the scatter in the pressure profile by \cite{2010A&A...517A..92A} and is in addition to the $P_{500} \propto M_{500}^{2/3}$ self-similar scaling already accounted for in the $P_{500}$ normalization.  The best-fit parameters for the median profiles are given in Table \ref{tab:gnfwfit}. We compare to ``universal'' profiles calculated for other samples from \cite{2010A&A...517A..92A} and \cite{2013A&A...550A.131P}. We note that the pressure profiles for the CEREAL sample agree well with previously published average pressure profiles at all radii, indicating that these earlier works were properly sampling the population of clusters. However, the CEREAL sample is able to provide significantly tighter constraints on the parameters of the universal profile. In Table \ref{tab:gnfwfit}, the last row shows the best-fit parameters with 68\% confidence intervals from \cite{2013A&A...550A.131P}. While they fix $\gamma$ rather than $\beta$, our constraints on $P_{500}$, $c_{500}$, and $\alpha$ are much better. Our \textit{weakest} constraint (on $c_{500}$) is $\sim20\%$ of the parameter value, whereas their \textit{best} constraint (on the lower bound of $P_{500}$) is $\sim20\%$.

\begin{figure}
    \centering
    \includegraphics[width=0.9\linewidth]{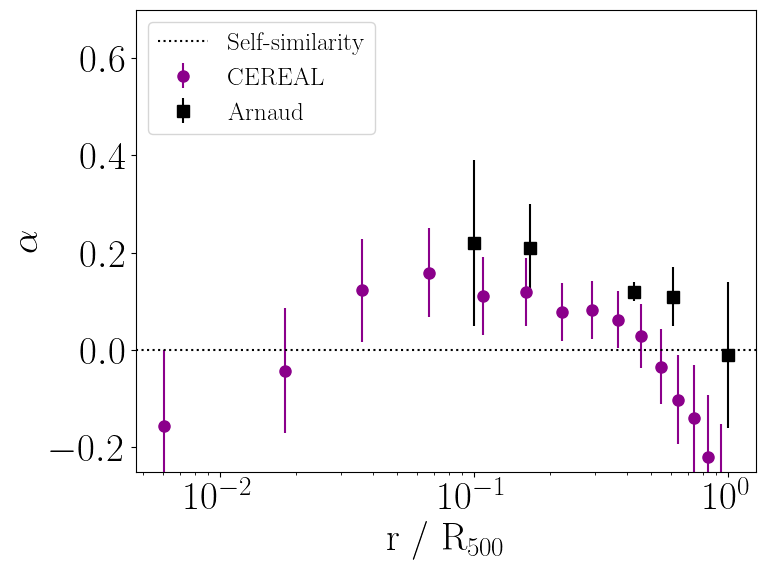}
    \caption{The slope of the pressure-mass relation as a function of cluster radius. The errorbars reflect fit uncertainty from fitting a straight line to $P/P_{500}(r)$ versus $M_{500}$ in log space as well as scatter coming from errors in both scaled pressure (including measurement error on density, temperature, and mass) and measurement errors in $M_{500}$ from \textit{Planck} SZ measurements \citep{2016A&A...594A..27P}. The black data points represent the relation found in \cite{2010A&A...517A..92A}. Note that their radii values, which are quoted in terms of different overdensity radii, are converted to fractions of $R_{500}$ using an NFW profile and a concentration ($c_{500c}$) value of 3.7 following \cite{2015ApJ...806....4M}. The black dotted line represents the expectation from self-similarity once the $P_{500}$ scaling has been applied.}
    \label{fig:alpha}
\end{figure}

As noted above, we expect there to be some mass dependence of the pressure. From self-similarity, the scaling should be $P_{500} \propto M_{500}^{2/3}$ \citep{2005RvMP...77..207V}. However, \cite{2010A&A...517A..92A} found a steeper slope of $\sim0.89$ in cluster cores ($\sim 0.1 R_{500}$). In order to examine this mass dependence for our sample, we consider the entire set of 168 profiles scaled by $P_{500}$ and by $f(M_{500})$, now leaving $\alpha$ as a free parameter in which we are interested. We follow a similar procedure to that presented in Figure 4 of \cite{2010A&A...517A..92A}. For each of the 15 radii used in the calculation of the density profiles, we evaluate $P/P_{500}$ at that radius and plot it against the cluster mass. We fit a power law in mass to the set of points to find the slope $\alpha$ for each radius and ultimately plot $\alpha(x)$ in Figure \ref{fig:alpha}. Here, a larger $\alpha$ value represents a steeper dependence of pressure on mass. The fitting is done using \texttt{ltsfit} \citep{2013MNRAS.432.1709C}, which accounts for the errorbars on mass and pressure values as well as the intrinsic scatter of the pressures, and the errorbars in Figure \ref{fig:alpha} reflect fit uncertainty.

Again, the expectation from self-similarity for an ideal gas of constant density in virial equilibrium is that pressure should scale with $M_{500}^{2/3}$ \citep{2005RvMP...77..207V, 2010A&A...517A..92A}. We see in Figure \ref{fig:alpha} that the pressure versus mass scaling is in good agreement with the results found in \cite{2010A&A...517A..92A}. Note that, since this slope has been calculated for pressure values which were already scaled by $P_{500}$, any non-zero $\alpha$ value measured here represents a deviation from the self-similar expectation. Such deviations are likely attributed to the effects of non-gravitational physics such as sloshing and mergers, which can enhance the pressures. Interestingly, the pressure in the cluster center appears to follow the self-similar scaling of pressure, despite this being where AGN feedback ought to dominate. This implies either that the AGN is doing isobaric work on its surroundings (i.e., slow displacement of fluid elements; e.g., \citealt{2016MNRAS.463.1057C}), or that multiple non-isobaric terms are cancelling one another in the cores. We note, as found in \cite{2010A&A...517A..92A}, that the deviation from self-similarity is consistent with zero at $R_{500}$, where we expect gravity to dominate. We will further discuss limitations of this analysis which may contribute to the observed breaking of self-similarity in \S\ref{sec:limits}.

%However, it has been demonstrated that this assumption breaks down in cluster cores, where AGN feedback is dominant \citep[see e.g.,][]{2009ApJS..182...12C, 2010A&A...517A..92A, 2021ApJ...910...14G}. In line with this reasoning, we see in Figure \ref{fig:alpha} that the pressure versus mass scaling behaves differently in different radial ranges. In the cluster centers ($r<0.05 R_{500}$), the pressure profiles agree quite well between the low-mass and high-mass subsamples. This is a violation of self-similarity and points toward the dominant physics in the cores being something beyond gravity. In the intermediate radial regime ($0.05 R_{500} < r < 0.5 R_{500}$), the slope of the pressure-mass relation is roughly consistent with the $\alpha=2/3$ scaling we would expect from self-similarity. However, in the cluster outskirts ($r>0.5 R_{500}$), we observe that that the pressure values continue to become increasingly more mass-dependent. This could either be the result of astrophysical processes (e.g., gas clumping) or systematics in our analysis (e.g., background handling) which are not accurately captured by our errorbars. We will discuss the latter further in \S\ref{sec:limits}.

\subsection{Entropy}

\begin{figure}[t]
    \centering
    \includegraphics[width=\linewidth]{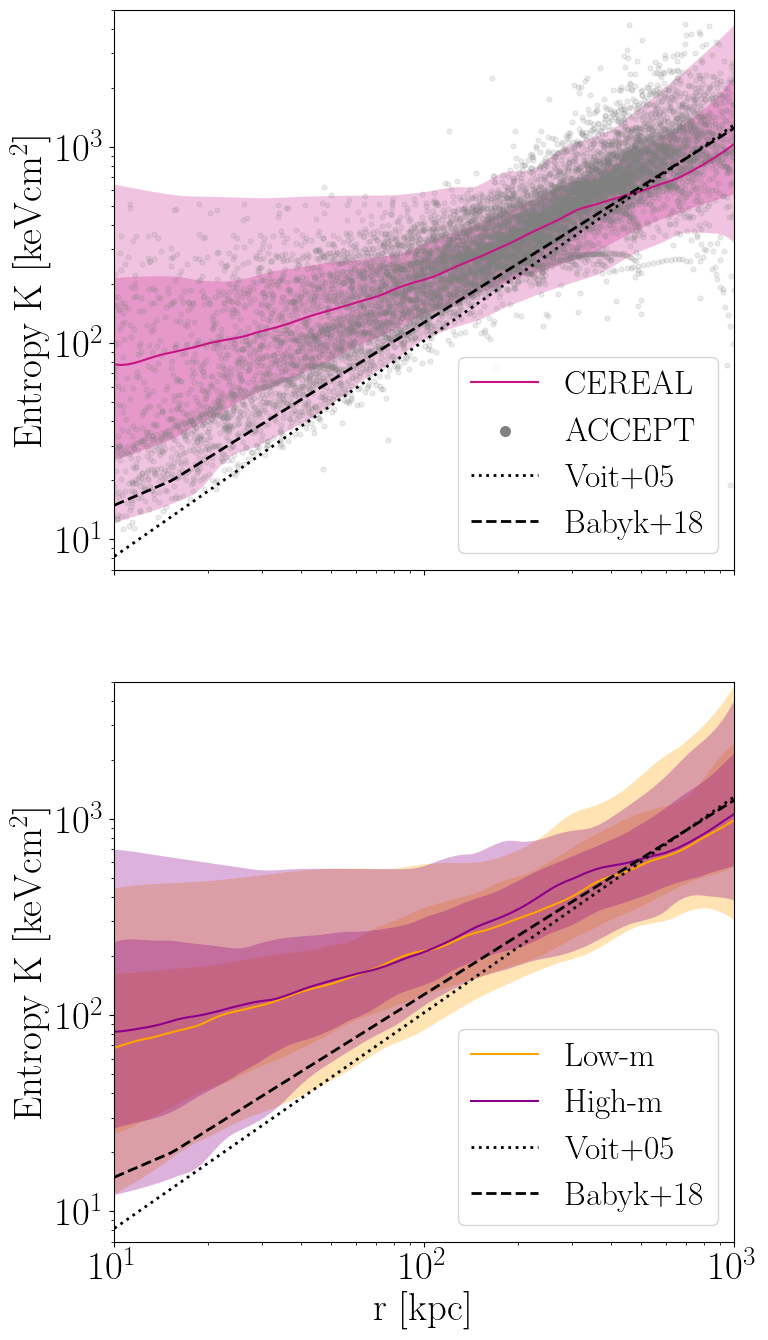}
    \caption{The entropy profiles for (top) the entire CEREAL sample with the \textit{ACCEPT} datapoints from \cite{2009ApJS..182...12C} overplotted for comparison and (bottom) the low-mass and high-mass CEREAL subsamples. The lines represent the median profile for each sample and the errorbars represent the 68\% and 95\% confidence intervals. They have been lightly smoothed to improve the visualization. The black dotted line represents the $K\propto r^{1.1}$ relation from \cite{2005MNRAS.364..909V}, and the black dashed line represents the best-fit relation for the entire sample from \cite{2018ApJ...862...39B}.}
    \label{fig:Kprofs}
\end{figure}

We show the median entropy profiles as well as the 68\% and 95\% confidence intervals encompassing the scatter for the entire CEREAL sample and the two mass subsamples in Figure \ref{fig:Kprofs}. At all radii, the groups and clusters have fully consistent entropy profile distributions. Entropy as it is defined here is a quantity that is not only self-similar but has been shown to follow a powerlaw with radius without regard for cluster mass \citep{2006ApJ...643..730D, 2009ApJS..182...12C}, particularly in cluster outskirts, where gravity is the dominant physics. Therefore, the consistency between the groups and clusters at large radii is unsurprising. We find that the profiles for both subsamples approach the expected $K \propto r^{1.1}$ from \cite{2005MNRAS.364..909V} as well as the observed best-fit relation from \cite{2018ApJ...862...39B} at $r \sim R_{500}$. There is no indication of a flattening or turnover at large radius as was previously observed for some systems \citep[e.g.,][]{2009MNRAS.395..657G, 2009PASJ...61.1117B, 2010PASJ...62..371H, 2011Sci...331.1576S}, although we make no attempt to constrain the entropy outside $R_{500}$. Our profiles do demonstrate much shallower slopes in the cores, consistent with \cite{2006ApJ...643..730D}, \cite{2009ApJS..182...12C}, \cite{2017ApJ...851...66H}, and \cite{2018ApJ...862...39B}. This implies that the process responsible for elevating the entropy above the baseline entropy profile is operating consistently across the mass range probed here ($10^{14}-10^{15} M_\odot$). For reference, we compare the CEREAL sample to the entropy values calculated for all of the clusters in the \textit{ACCEPT} sample from \cite{2009ApJS..182...12C}. We observe that the median entropy values are generally higher at small radii for the CEREAL clusters than for the \textit{ACCEPT} clusters, which is in good agreement with the lower cool-core fraction of CEREAL. Outside of the cores ($r>100$ kpc), the agreement between \textit{ACCEPT} and CEREAL is excellent.

\section{Limitations and Extensions}\label{sec:systematics}

The CEREAL sample was explicitly designed to be a low-redshift anchor for evolutionary studies that is less subject to cool core bias than X-ray-selected samples. To that end, the data are best suited to providing information about cluster cores. Here, we address limitations of the sample that are introduced by its design as well as possible future avenues for studying CEREAL clusters at large radii.

\subsection{Limitations}\label{sec:limits}

The minimum exposure time for the \textit{Chandra} observations for newly-observed CEREAL clusters was determined such that we should obtain at least 2000 total counts for each cluster based on \cite{2020ApJ...892..102L}. However, we also made use of all available archival observations, leading to some clusters having significantly deeper exposures. This is particularly true in the high-mass subsample, which contains many more archival clusters; 64/108 (59\%) of the high-mass clusters had archival data versus 16/60 (27\%) of the low-mass clusters. Therefore, we are subject to a bias toward lower S/N for the low-mass subsample. To minimize the effect of this bias, we have implemented a uniform binning scheme to produce the density profiles, rather than a S/N-based binning scheme, which would lead to us probing cluster cores at smaller radii in higher S/N systems.

We emphasize the difficulty of constraining cluster temperatures with shallow exposures, which was recently highlighted in \cite{2026A&A...711A.213S}. This is particularly applicable to non-cool cores, and we note in Figure \ref{fig:K0compare} that the constraints on central entropy, central cooling time, and central density (as evidenced by the errorbars) are best for cool core clusters, where strong central emission allows us to better constrain the thermodynamic profiles in the centers. Given the data quality that we present here, with at least 3 temperature bins per cluster, we are able to constrain, at minimum, the temperature normalization and central temperature decline of the profiles. This should allow us to distinguish cool-core clusters from non-cool cores. However, \cite{2017ApJ...837...51H} cautioned against using central temperatures (and quantities derived therein, like central entropy) to interpret cluster cooling state given the low numbers of X-ray counts obtained from small central regions, particularly for non-cool cores. Future high-redshift cluster observations in the X-ray will face even more difficulties in obtaining large numbers of X-ray counts, so the quality of the data that we present here is (by design) sufficient for comparison to high-redshift cluster samples.

\begin{figure}
    \centering
    \includegraphics[width=0.9\linewidth]{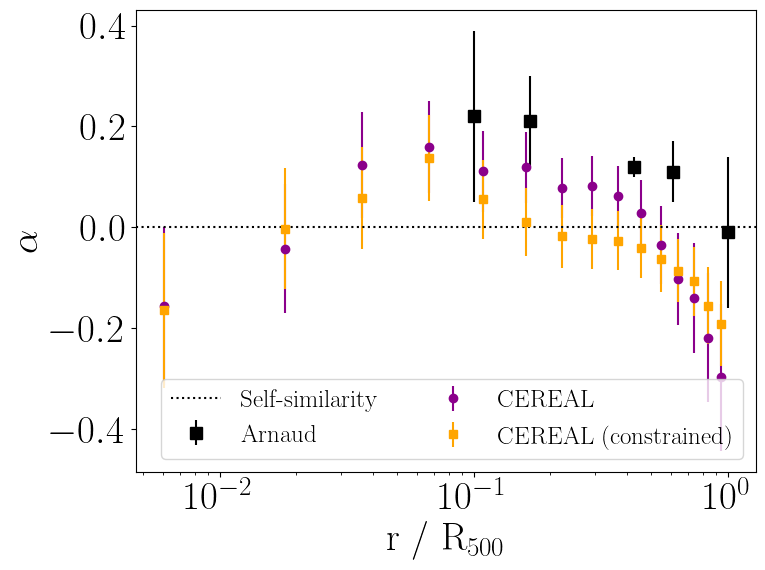}
    \caption{A revised version of Figure \ref{fig:alpha}. The purple points here are the same as in the original analysis described in \S\ref{sec:Presults}. The orange points are calculated similarly, except using a temperature model that is constrained to only two free parameters for each cluster, regardless of S/N, as described in \S\ref{sec:limits}. We find that the S/N-limited temperature constraints tend to drive the relation toward self-similar.}
    \label{fig:2p_alpha}
\end{figure}

This limits the capabilities of our sample, however, in constraining the properties of cluster outskirts. For the clusters with the lowest S/N, the outer regions of their temperature profiles are fixed to the median profile found in \cite{2006ApJ...640..691V}. In order to investigate the effect of this bias on our analysis of the pressure versus mass scaling, we have computed versions of the temperature profiles for all clusters in which only $T_0$ and $T_\mathrm{min}/T_0$ are allowed to vary, with all other parameters fixed to the best-fit values from \cite{2006ApJ...640..691V}. We then repeat the procedure used to produce Figure \ref{fig:alpha} in which we calculate pressure as a function of mass in each radial bin and show the results in Figure \ref{fig:2p_alpha}. As expected, the general effect of constraining the models in this way is to drive the pressure scaling towards the self-similar expectation. Any deviation from self-similarity is somewhat model-dependent, and proper constraints at large radius would require data that is more sensitive in the cluster outskirts (see \S\ref{sec:extensions}). However, we detect the deviation from self-similarity at intermediate radii regardless of the modeling used, so the conclusions of \S\ref{sec:Presults} and \cite{2010A&A...517A..92A} still hold.

In addition, our analysis at large radii is affected by our handling of the background. We have chosen to use local (on-chip) regions to estimate the background rate. The largest clusters in the CEREAL sample nearly fill the entire ACIS-I field of view, meaning that our selected background regions may be including some emission from the cluster outskirts, leading us to over-estimate and over-subtract the background. Therefore, we advise caution in using the results presented here to make interpretations about the CEREAL clusters at large radii.

%An additional consideration is the effect of using the \textit{Planck}-derived mass values in this analysis. We use $M_{500}$ to calculate $R_{500}$, so any errors in mass would cause all radii used to compute the profiles to shift by $(\Delta M_{500})^{1/3}$. This would affect, for example, the calculations of our cool core metrics, given that they are evaluated at specific overdensity radii. If a cluster mass was smaller than assumed here, then its entropy profiles would shift inward, leading to a higher central entropy value and potentially causing it to go from being classified as a cool-core to a non-cool core. Further, $M_{500}$ factors into the characteristic pressure $P_{500}$, so mass errors would propagate as $(\Delta M_{500})^{2/3}$. For any given cluster, therefore, an overestimate of the mass would cause the pressure profile to shift both inward and upward. This would lead to the calculation of higher pressure values for lower masses, therefore decreasing measurements of $\alpha$ and affecting the behavior seen in Figure \ref{fig:alpha}.

\subsection{Extensions}\label{sec:extensions}

There are several potential options for studying the CEREAL clusters in their outskirts. First, the sample was selected such that each cluster would be observed with at least 5000 counts in the full-depth eROSITA All Sky Survey \citep[eRASS8;][]{2012MNRAS.422...44P}. Given that eROSITA has completed 4 of its intended 8 scans of the sky, we expect that each cluster should be observed with about half as many counts. This will still allow an extended analysis of the CEREAL clusters out beyond $R_{500}$. A joint \textit{Chandra}-eROSITA analysis would take advantage of the \textit{Chandra} resolution to identify substructure as well as point sources and capitalize on the large eROSITA field of view to probe thermodynamics on large scales. This would build upon \textit{Suzaku} studies of the ICM at $\gtrsim R_{200}$ \citep[e.g.,][]{2013SSRv..177..195R}, exploring gas physics like shocks and clumping. Critically, the eROSITA data would provide constraints on the temperature profiles at large radii, allowing us to better quantify deviations from (or consistency with) self-similarity at $\sim R_{500}$.

Further, since the CEREAL sample is \textit{Planck}-selected, we have this data available for all clusters. Previous work \citep[e.g.,][]{2021ApJ...918...43R, 2023ApJ...948...49R} has demonstrated the power of combining X-ray and SZ data in studying cluster emission on large scales. Lastly, we could implement a stacking analysis as in \cite{2014ApJ...794...67M} and \cite{2016ApJ...826..124M}. In particular, the latter used this approach to constrain the average cluster metallicity profile, which is especially difficult to do for individual observations with low count levels. This would provide an important reference point for studies of chemical enrichment of the ICM over cosmic time.

\section{Conclusions}

With the CEREAL sample, we aim to paint a complete picture of low-redshift clusters spanning a wide range of masses for a population with a well-understood selection function. In this analysis, we present:
\begin{itemize}
    \item Revised estimates of the cool core fractions: $0.12^{+0.03}_{-0.03}$ for high-mass clusters and $0.20^{+0.06}_{-0.05}$ for low-mass clusters. We do not observe a strong dependence of the cool-core fraction on mass when calculated using either central entropy or temperature-based metrics, consistent with our previous analysis of the CEREAL sample in Paper I. This is in tension with results from simulations, which tend to produce a larger abundance of cool-cores in low-mass halos than in high-mass halos.
    \item New constraints on the universal temperature profile for an SZ-selected sample of low-redshift clusters. This profile is consistent with previous works at large radius, though the data have limited constraining power in this regime. Importantly, our universal profile has a flat (i.e., isothermal) temperature gradient in the center, implying that the median cluster is a non-cool core. This is inconsistent with previous works on X-ray-selected clusters, which find an average profile with a central temperature decrement.
    \item The tightest constraints to date on the universal pressure profile over the radial range $0.01R_{500}<r<R_{500}$ for galaxy groups and clusters. The shape of this average profile is constrained a factor of $\sim$3$\times$ better over this radial range than in previous works.
    \item Confirmation that the entropy profile is universal among galaxy groups and clusters, with no evidence for flattening at large radii in the average profile. The profiles do demonstrate shallower slopes at small radii, indicative of core processes that elevate the central entropy.
    \item Evidence that all thermodynamic quantities examined here (i.e., temperature, pressure, and entropy) have maximal scatter in cluster cores, where localized, non-gravitational processes dominate, and minimal scatter at $\sim 0.5 R_{500}$. We also observe large scatter at $\sim R_{500}$, where many CEREAL observations become background-dominated.
    \item The strongest constraints to date on the radially-dependent scaling of cluster pressure with mass, calculated using a sample that is unbiased toward cool cores. Consistent with previous works, we find that the pressure profile violates self-similarity at intermediate cluster radii ($\sim 0.1-0.5 R_{500}$), leading to a $M^1$ scaling of pressure with mass, rather than $M^{2/3}$ as predicted by the self-similar model.
\end{itemize}

\noindent Future work will include evolutionary studies which extend these analyses to higher redshift as well as joint studies in combination with eROSITA and \textit{Planck} data to probe larger radii. Further, the CEREAL sample data will be publicly available for a wide range of additional measurements and studies to better anchor our understanding of clusters in the local Universe.

\section*{Data Availability}
The data presented in this article are available via \dataset[DOI: 10.5281/zenodo.23811586]{https://doi.org/10.5281/zenodo.23811586}.

\begin{acknowledgments}
Support for this work was provided to L.W.\ and M.M.\ by NASA through Chandra Award Numbers GO2-23117X and GO4-25083 issued by Chandra, which is operated by the Smithsonian Astrophysical Observatory for and on behalf of the National Aeronautics Space Administration under contract NAS803060.
\end{acknowledgments}


\vspace{5mm}
\facilities{CXO, Planck}


\software{astropy \citep{2013A&A...558A..33A, 2018AJ....156..123A, 2022ApJ...935..167A}, CIAO \citep{2006SPIE.6270E..1VF} }



\bibliography{references}{}
\bibliographystyle{aasjournal}

\clearpage

\appendix
\setcounter{table}{0}
\renewcommand{\thetable}{A\arabic{table}}

\section{Cluster profiles}

\begingroup
\begin{longtable}{c|c|c|c|c|c|c|c|c}
    % --- Caption and First Header ---
    \caption{The best-fit parameters describing the radial density profiles of each cluster in the form of Equation \ref{eq:dens}. The low-mass clusters are listed first, followed by the high-mass clusters.}
    \label{tab:longdensitytable}
    \\ 
    \hline
    \textbf{Name} & \boldmath{$\log (n_0/\mathrm{cm}^{-3})$} & \boldmath{$\log (r_c/\mathrm{kpc})$} & \boldmath{$\log (r_s/\mathrm{kpc})$} & \boldmath{$\alpha$} & \boldmath{$\beta$} & \boldmath{$\epsilon$} & \boldmath{$\log (n_{02}/\mathrm{cm}^{-3})$} & \boldmath{$\log (r_{c2}/\mathrm{kpc})$}  \\ \hline \hline
    \endfirsthead

    % --- Header for every subsequent page ---
    \hline
    \textbf{Name} & \boldmath{$\log (n_0/\mathrm{cm}^{-3})$} & \boldmath{$\log (r_c/\mathrm{kpc})$} & \boldmath{$\log (r_s/\mathrm{kpc})$} & \boldmath{$\alpha$} & \boldmath{$\beta$} & \boldmath{$\epsilon$} & \boldmath{$\log (n_{02}/\mathrm{cm}^{-3})$} & \boldmath{$\log (r_{c2}/\mathrm{kpc})$}  \\ \hline \hline
    \endhead

    % --- Table Data ---
PSZ2G000.04+45.13 & -2.56 & 2.02 & 3.51 & 0.00 & 0.39 & 0.10 & 2.52 & -0.85\\
PSZ2G006.68-35.55 & -2.55 & 2.28 & 3.52 & 0.00 & 0.50 & 0.10 & -1.91 & 1.46\\
PSZ2G007.76-36.83 & -3.02 & 1.88 & 3.45 & 0.00 & 0.27 & 0.10 & -2.68 & 2.15\\
PSZ2G008.80-35.18 & -2.23 & 2.04 & 2.70 & 0.00 & 0.48 & 5.00 & -1.49 & 1.61\\
PSZ2G018.73+23.56 & -2.62 & 2.28 & 3.51 & 0.29 & 0.49 & 0.10 & 2.13 & -0.75\\
PSZ2G018.84+22.43 & -2.53 & 2.40 & 3.50 & 0.00 & 0.77 & 0.10 & 2.64 & -1.00\\
PSZ2G028.63+50.15 & -2.76 & 2.52 & 2.71 & 0.00 & 1.20 & 5.00 & -2.29 & 1.51\\
PSZ2G033.46-48.43 & -2.40 & 1.74 & 3.52 & 1.97 & 0.34 & 0.10 & -2.06 & 1.93\\
PSZ2G037.05-70.55 & -3.97 & 2.64 & 3.43 & 2.56 & 0.10 & 0.10 & -2.33 & 1.97\\
PSZ2G041.43-66.81 & -2.32 & 2.09 & 3.45 & 0.00 & 0.63 & 0.10 & -1.80 & 1.26\\
PSZ2G045.50-37.21 & -2.78 & 2.65 & 2.68 & 0.00 & 1.20 & 5.00 & -2.06 & 1.95\\
PSZ2G047.73-60.15 & -3.24 & 2.92 & 3.10 & 1.67 & 1.20 & 5.00 & -2.41 & 2.18\\
PSZ2G048.75+53.18 & -3.03 & 2.88 & 2.73 & 1.23 & 1.20 & 5.00 & -1.88 & 1.77\\
PSZ2G049.32+44.37 & -2.40 & 2.03 & 2.74 & 0.00 & 0.43 & 1.40 & -1.96 & 1.27\\
PSZ2G049.69-49.46 & -3.00 & 2.58 & 2.72 & 1.82 & 0.52 & 1.33 & -2.05 & 2.12\\
PSZ2G059.72-46.21 & -2.73 & 2.06 & 3.43 & 0.00 & 0.39 & 0.10 & -7.70 & 0.16\\
PSZ2G062.44-46.43 & -3.99 & 2.99 & 3.49 & 2.21 & 0.10 & 0.10 & -2.67 & 2.19\\
PSZ2G065.32-64.84 & -1.74 & 1.72 & 2.71 & 1.42 & 0.52 & 2.89 & -1.51 & 1.73\\
PSZ2G065.81-83.77 & -2.34 & 1.83 & 2.68 & 0.00 & 0.36 & 2.23 & -1.52 & 1.26\\
PSZ2G072.40-78.45 & -2.37 & 1.97 & 2.73 & 0.00 & 0.42 & 5.00 & 1.18 & -0.44\\
PSZ2G080.41-33.24 & -2.57 & 2.16 & 2.84 & 0.00 & 0.39 & 4.12 & -2.25 & 2.20\\
PSZ2G083.14+66.57 & -2.72 & 2.32 & 2.64 & 1.92 & 0.71 & 0.10 & -1.73 & 1.69\\
PSZ2G091.40-51.01 & -3.51 & 2.98 & 2.92 & 0.00 & 0.10 & 5.00 & -2.04 & 1.74\\
PSZ2G099.57-58.64 & -2.49 & 2.39 & 2.65 & 0.00 & 0.97 & 0.10 & -1.99 & 1.75\\
PSZ2G113.29-29.69 & -2.44 & 2.36 & 2.72 & 0.00 & 0.66 & 0.48 & -2.37 & 1.82\\
PSZ2G114.79-33.71 & -2.83 & 2.45 & 2.73 & 0.61 & 0.53 & 1.19 & -2.28 & 1.83\\
PSZ2G114.90-34.35 & -2.96 & 2.87 & 2.68 & 0.00 & 1.20 & 5.00 & -1.82 & 1.28\\
PSZ2G135.19+57.88 & -2.66 & 2.25 & 3.43 & 0.29 & 0.63 & 0.10 & -1.59 & 1.06\\
PSZ2G137.74-27.08 & -2.71 & 2.57 & 2.69 & 0.00 & 0.76 & 2.46 & -2.31 & 1.71\\
PSZ2G147.11+21.84 & -2.90 & 2.21 & 3.49 & 1.32 & 0.43 & 0.10 & -2.45 & 2.19\\
PSZ2G152.70+25.46 & -2.51 & 2.32 & 3.47 & 0.00 & 0.65 & 0.10 & -1.69 & 1.61\\
PSZ2G162.33+25.03 & -2.80 & 2.32 & 3.46 & 0.00 & 0.46 & 0.10 & -1.70 & 1.28\\
PSZ2G178.94+56.00 & -2.78 & 2.60 & 2.65 & 0.48 & 1.20 & 5.00 & -1.83 & 1.30\\
PSZ2G192.18+56.12 & -2.42 & 2.10 & 3.49 & 0.00 & 0.52 & 0.10 & -2.27 & 1.47\\
PSZ2G198.47-23.69 & -2.65 & 2.62 & 2.72 & 0.00 & 1.20 & 5.00 & -2.28 & 1.96\\
PSZ2G200.63-64.71 & -2.56 & 2.33 & 3.44 & 0.00 & 0.79 & 0.10 & 1.94 & -0.72\\
PSZ2G206.22+24.89 & -2.79 & 1.65 & 3.43 & 1.95 & 0.29 & 0.10 & -2.54 & 2.13\\
PSZ2G224.38-24.95 & -2.39 & 2.14 & 3.45 & 0.00 & 0.63 & 0.10 & 2.50 & -1.00\\
PSZ2G226.16-21.95 & -2.36 & 2.11 & 2.94 & 0.00 & 0.45 & 5.00 & 2.64 & -1.00\\
PSZ2G228.62+68.44 & -3.39 & 2.98 & 2.84 & 1.61 & 1.20 & 5.00 & -1.48 & 1.20\\
PSZ2G261.88+62.85 & -2.56 & 2.20 & 3.44 & 0.00 & 0.76 & 0.10 & 0.41 & -0.22\\
PSZ2G268.30+28.89 & -2.91 & 2.90 & 2.90 & 0.27 & 1.20 & 5.00 & -2.36 & 2.16\\
PSZ2G277.38+47.07 & -3.25 & 2.81 & 2.68 & 2.12 & 1.20 & 0.82 & -1.70 & 1.64\\
PSZ2G283.91+73.87 & -3.33 & 3.00 & 3.13 & 0.00 & 0.10 & 5.00 & -2.61 & 2.00\\
PSZ2G284.59+70.84 & -2.69 & 2.24 & 3.43 & 0.00 & 0.84 & 0.10 & 1.97 & -0.82\\
PSZ2G295.34+23.34 & -2.66 & 2.14 & 3.29 & 0.00 & 0.36 & 5.00 & 2.12 & -0.95\\
PSZ2G302.85-88.63 & -2.83 & 2.52 & 2.70 & 0.00 & 0.71 & 0.10 & 1.06 & -0.35\\
PSZ2G314.26-55.35 & -3.31 & 2.95 & 2.72 & 0.52 & 0.10 & 2.71 & -1.66 & 1.40\\
PSZ2G321.98-47.96 & -2.70 & 2.45 & 3.51 & 1.04 & 0.59 & 0.10 & -2.49 & 2.03\\
PSZ2G322.77+59.52 & -2.61 & 1.98 & 3.48 & 0.25 & 0.40 & 0.10 & -1.70 & 1.05\\
PSZ2G324.54-44.97 & -2.08 & 1.76 & 2.94 & 0.00 & 0.43 & 2.81 & -1.37 & 1.22\\
PSZ2G336.60-55.43 & -2.61 & 2.52 & 3.52 & 0.00 & 0.77 & 0.10 & -1.62 & 1.23\\
PSZ2G340.46-52.20 & -2.60 & 1.67 & 2.83 & 0.62 & 0.25 & 5.00 & 2.71 & -1.00\\
PSZ2G342.51-50.97 & -2.42 & 2.14 & 3.44 & 0.42 & 0.57 & 4.39 & -1.85 & 1.53\\
PSZ2G346.30-30.35 & -3.29 & 2.99 & 2.79 & 0.00 & 0.10 & 2.88 & -2.59 & 2.16\\
PSZ2G346.36-77.71 & -2.89 & 2.26 & 2.98 & 0.00 & 0.41 & 5.00 & -2.55 & 2.09\\
PSZ2G352.28-77.66 & -2.50 & 2.16 & 3.00 & 0.00 & 0.41 & 5.00 & -1.99 & 1.48\\
PSZ2G356.53+28.66 & -2.50 & 2.37 & 2.69 & 1.57 & 0.74 & 0.10 & -1.68 & 1.83\\
PSZ2G358.21-87.49 & -2.26 & 2.29 & 3.50 & 0.00 & 0.75 & 0.10 & -1.62 & 1.39\\
PSZ2G358.94-70.57 & -2.65 & 2.44 & 2.67 & 1.50 & 0.96 & 0.10 & -1.67 & 1.59\\
\multicolumn{9}{c}{\makebox[\linewidth]{\leaders\hbox{\kern2pt--\kern2pt}\hfill\kern0pt}} \\
PSZ2G000.13+78.04 & -2.61 & 2.40 & 3.54 & 0.00 & 0.58 & 0.10 & -1.81 & 1.39\\
PSZ2G000.40-41.86 & -2.26 & 2.14 & 3.54 & 0.06 & 0.54 & 4.59 & 2.67 & -1.00\\
PSZ2G002.82+39.23 & -2.34 & 2.34 & 2.86 & 0.00 & 0.56 & 3.87 & -2.18 & 2.00\\
PSZ2G003.91-42.03 & -2.67 & 2.13 & 3.53 & 0.00 & 0.38 & 0.10 & -2.55 & 2.23\\
PSZ2G003.93-59.41 & -2.17 & 2.26 & 2.89 & 0.00 & 0.59 & 2.69 & -6.80 & 0.29\\
PSZ2G006.38+62.03 & -2.83 & 2.63 & 2.74 & 0.00 & 1.11 & 0.22 & -1.67 & 1.34\\
PSZ2G014.09+38.38 & -3.00 & 3.02 & 2.89 & 0.00 & 1.20 & 5.00 & -2.40 & 2.22\\
PSZ2G018.32-28.50 & -1.57 & 1.76 & 2.82 & 0.00 & 0.51 & 2.91 & -0.83 & 1.43\\
PSZ2G021.10+33.24 & -1.92 & 2.06 & 3.60 & 1.42 & 0.58 & 0.10 & -0.83 & 1.44\\
PSZ2G024.44+22.76 & -1.79 & 1.94 & 2.97 & 0.00 & 0.57 & 5.00 & -1.34 & 1.50\\
PSZ2G026.73-38.94 & -2.89 & 2.92 & 2.82 & 0.00 & 1.20 & 5.00 & -2.57 & 2.07\\
PSZ2G028.89+60.13 & -2.33 & 2.32 & 2.75 & 1.52 & 0.71 & 0.10 & -1.60 & 1.65\\
PSZ2G033.97-76.61 & -2.84 & 2.88 & 2.83 & 1.82 & 1.20 & 5.00 & -1.66 & 1.92\\
PSZ2G039.85-39.96 & -3.06 & 2.62 & 3.56 & 0.72 & 0.38 & 0.10 & -2.54 & 2.10\\
PSZ2G041.45+29.10 & -2.70 & 2.61 & 2.77 & 0.00 & 0.76 & 0.10 & 0.43 & -0.09\\
PSZ2G045.13+67.78 & -2.94 & 2.61 & 2.74 & 0.00 & 0.54 & 0.95 & -2.49 & 2.03\\
PSZ2G047.71-59.47 & -2.80 & 2.59 & 2.73 & 1.18 & 0.73 & 0.10 & -2.16 & 2.15\\
PSZ2G049.18+65.05 & -2.20 & 1.92 & 3.06 & 0.00 & 0.50 & 5.00 & -1.34 & 1.42\\
PSZ2G049.22+30.87 & -1.81 & 1.93 & 3.15 & 0.99 & 0.56 & 5.00 & -1.38 & 1.67\\
PSZ2G054.99+53.41 & -2.26 & 2.17 & 3.55 & 0.00 & 0.53 & 0.10 & -12.57 & 2.21\\
PSZ2G055.59+31.85 & -1.73 & 1.95 & 3.59 & 0.00 & 0.56 & 2.94 & -1.50 & 1.66\\
PSZ2G055.95-34.89 & -3.01 & 3.06 & 3.11 & 0.82 & 1.20 & 5.00 & 2.81 & -1.00\\
PSZ2G057.08-74.45 & -2.68 & 1.74 & 2.74 & 2.34 & 0.19 & 1.08 & -2.26 & 2.03\\
PSZ2G057.73+51.58 & -2.84 & 2.77 & 2.77 & 0.20 & 1.20 & 5.00 & -14.88 & 1.80\\
PSZ2G059.81-39.09 & -2.29 & 2.23 & 3.53 & 0.00 & 0.58 & 0.10 & -1.19 & 0.97\\
PSZ2G067.17+67.46 & -1.96 & 2.26 & 3.59 & 0.00 & 0.75 & 0.10 & -1.61 & 1.61\\
PSZ2G067.52+34.75 & -2.64 & 2.57 & 2.89 & 1.27 & 1.20 & 5.00 & -1.01 & 1.32\\
PSZ2G070.08-31.79 & -3.09 & 2.92 & 2.86 & 1.33 & 1.20 & 5.00 & -1.88 & 2.01\\
PSZ2G073.97-27.82 & -2.24 & 2.67 & 2.84 & 0.00 & 1.18 & 0.10 & -1.57 & 2.04\\
PSZ2G074.75-24.59 & -2.41 & 2.16 & 3.35 & 0.00 & 0.59 & 5.00 & -1.98 & 2.08\\
PSZ2G083.86+85.09 & -3.21 & 3.05 & 2.94 & 1.19 & 1.20 & 5.00 & -2.26 & 2.21\\
PSZ2G092.16-66.01 & -2.07 & 2.24 & 3.12 & 0.00 & 0.66 & 5.00 & -1.07 & 1.24\\
PSZ2G092.71+73.46 & -2.18 & 2.20 & 3.60 & 0.00 & 0.54 & 0.10 & -2.38 & 1.84\\
PSZ2G097.72+38.12 & -2.27 & 2.27 & 3.57 & 0.00 & 0.63 & 0.10 & -2.20 & 1.75\\
PSZ2G101.52-29.98 & -2.51 & 2.64 & 2.74 & 0.00 & 1.20 & 5.00 & -1.85 & 2.01\\
PSZ2G104.71-54.54 & -2.42 & 1.85 & 3.06 & 0.00 & 0.30 & 5.00 & -2.16 & 1.68\\
PSZ2G113.81+44.35 & -2.44 & 1.82 & 2.93 & 0.00 & 0.23 & 5.00 & -0.06 & 0.02\\
PSZ2G114.99+70.36 & -2.32 & 2.02 & 2.83 & 0.11 & 0.36 & 1.97 & -0.59 & 0.18\\
PSZ2G118.58+28.57 & -2.85 & 2.48 & 2.83 & 1.32 & 0.18 & 5.00 & -2.19 & 2.26\\
PSZ2G124.20-36.48 & -2.66 & 2.50 & 3.59 & 0.00 & 0.64 & 0.10 & -1.76 & 1.89\\
PSZ2G125.30-27.99 & -2.83 & 2.92 & 2.77 & 0.00 & 1.20 & 5.00 & -2.40 & 1.81\\
PSZ2G127.44-34.74 & -2.49 & 2.49 & 2.74 & 0.00 & 0.84 & 0.10 & -12.85 & 1.03\\
PSZ2G140.63+29.45 & -2.20 & 2.32 & 3.53 & 0.00 & 0.76 & 0.10 & -1.27 & 1.58\\
PSZ2G143.62+42.61 & -3.10 & 3.05 & 3.10 & 0.24 & 0.94 & 5.00 & -2.61 & 2.23\\
PSZ2G145.19+32.14 & -2.35 & 2.32 & 3.07 & 0.00 & 0.62 & 5.00 & -1.85 & 1.89\\
PSZ2G149.39-36.84 & -2.52 & 2.23 & 2.94 & 0.27 & 0.39 & 5.00 & 0.69 & -0.27\\
PSZ2G149.75+34.68 & -3.17 & 3.13 & 3.16 & 1.23 & 1.20 & 5.00 & -2.14 & 2.19\\
PSZ2G150.90-39.05 & -2.72 & 2.81 & 2.77 & 0.00 & 1.20 & 5.00 & -2.33 & 2.15\\
PSZ2G153.00-58.26 & -2.33 & 2.20 & 3.16 & 0.00 & 0.54 & 5.00 & -2.08 & 2.23\\
PSZ2G159.91-73.50 & -2.44 & 2.36 & 3.54 & 0.00 & 0.54 & 5.00 & -2.23 & 2.30\\
PSZ2G161.94-48.17 & -2.60 & 2.82 & 2.85 & 0.00 & 1.20 & 5.00 & -2.25 & 2.08\\
PSZ2G162.49-71.98 & -2.79 & 2.30 & 3.52 & 1.27 & 0.45 & 0.10 & -2.51 & 2.22\\
PSZ2G163.69+53.52 & -2.22 & 2.14 & 2.93 & 0.00 & 0.51 & 5.00 & -1.41 & 1.17\\
PSZ2G166.09+43.38 & -2.39 & 2.23 & 3.06 & 0.00 & 0.44 & 5.00 & -2.14 & 2.27\\
PSZ2G166.62+42.13 & -3.02 & 3.06 & 3.15 & 0.00 & 1.02 & 5.00 & 1.53 & -0.68\\
PSZ2G175.69-85.98 & -2.50 & 2.22 & 2.93 & 0.53 & 0.28 & 5.00 & -1.18 & 1.12\\
PSZ2G176.25-52.57 & -2.36 & 2.53 & 3.03 & 0.00 & 0.88 & 5.00 & -2.18 & 2.08\\
PSZ2G180.60+76.65 & -3.28 & 3.08 & 2.97 & 1.51 & 0.96 & 5.00 & -1.89 & 1.98\\
PSZ2G182.59+55.83 & -2.84 & 2.64 & 2.77 & 1.67 & 0.34 & 4.64 & -1.88 & 2.00\\
PSZ2G187.53+21.92 & -1.96 & 1.76 & 3.54 & 0.63 & 0.47 & 0.10 & -2.07 & 2.23\\
PSZ2G189.53-25.10 & -2.28 & 2.41 & 2.77 & 0.87 & 0.75 & 0.10 & -1.61 & 1.75\\
PSZ2G195.75-24.32 & -2.71 & 2.47 & 2.82 & 0.42 & 0.25 & 3.10 & -2.09 & 1.74\\
PSZ2G200.95-28.16 & -3.13 & 3.06 & 2.96 & 0.00 & 0.85 & 5.00 & -2.28 & 0.73\\
PSZ2G208.60-26.00 & -2.15 & 1.99 & 3.00 & 0.00 & 0.34 & 5.00 & -1.74 & 1.57\\
PSZ2G208.80-30.67 & -2.78 & 3.06 & 2.98 & 0.00 & 1.20 & 5.00 & -2.28 & 2.16\\
PSZ2G212.82-84.04 & -2.91 & 2.99 & 3.00 & 0.52 & 1.20 & 5.00 & -2.20 & 2.24\\
PSZ2G214.61-22.70 & -2.23 & 2.40 & 3.55 & 0.00 & 0.77 & 0.10 & -2.02 & 1.78\\
PSZ2G215.19-49.65 & -2.62 & 2.16 & 3.04 & 0.00 & 0.34 & 5.00 & -3.11 & 2.25\\
PSZ2G215.61+22.61 & -2.53 & 2.47 & 2.96 & 0.65 & 0.78 & 5.00 & -0.05 & 0.12\\
PSZ2G218.81+35.51 & -2.80 & 2.29 & 3.55 & 1.42 & 0.45 & 0.10 & -2.12 & 2.24\\
PSZ2G219.88+22.83 & -2.89 & 2.41 & 3.12 & 0.00 & 0.38 & 5.00 & -0.67 & 0.46\\
PSZ2G220.11+22.91 & -2.14 & 2.01 & 3.52 & 0.00 & 0.57 & 0.10 & -1.48 & 1.25\\
PSZ2G222.99-65.70 & -2.76 & 2.90 & 2.87 & 0.00 & 1.20 & 5.00 & -2.33 & 2.08\\
PSZ2G224.00+69.33 & -2.46 & 2.26 & 3.54 & 0.00 & 0.52 & 1.66 & -2.20 & 1.98\\
PSZ2G225.48+29.41 & -2.39 & 2.54 & 2.74 & 0.00 & 1.20 & 0.16 & -1.89 & 1.52\\
PSZ2G226.75+48.95 & -2.52 & 2.45 & 3.52 & 0.00 & 0.75 & 0.10 & -2.15 & 2.04\\
PSZ2G244.71+32.50 & -2.38 & 2.23 & 2.87 & 0.00 & 0.47 & 5.00 & -5.35 & 2.24\\
PSZ2G249.38+33.26 & -2.09 & 2.10 & 3.55 & 1.27 & 0.60 & 0.10 & -1.52 & 1.49\\
PSZ2G250.89-36.24 & -2.97 & 2.91 & 2.80 & 0.00 & 0.29 & 5.00 & -2.07 & 2.25\\
PSZ2G253.13+57.49 & -2.40 & 2.24 & 2.88 & 0.00 & 0.51 & 5.00 & -1.70 & 1.31\\
PSZ2G253.48-33.72 & -2.09 & 2.13 & 3.26 & 0.00 & 0.63 & 5.00 & -1.82 & 1.54\\
PSZ2G256.53-65.70 & -2.79 & 2.61 & 2.78 & 0.00 & 0.31 & 3.29 & -1.75 & 2.00\\
PSZ2G257.32-22.19 & -3.00 & 2.43 & 2.95 & 1.85 & 0.13 & 5.00 & -2.29 & 2.20\\
PSZ2G263.14-23.41 & -1.93 & 2.11 & 3.57 & 0.00 & 0.60 & 0.10 & -1.33 & 1.52\\
PSZ2G263.68-22.55 & -3.24 & 3.13 & 3.10 & 1.44 & 1.20 & 5.00 & -1.98 & 2.20\\
PSZ2G280.17+47.83 & -2.86 & 2.64 & 2.79 & 0.00 & 0.33 & 3.76 & -2.44 & 2.26\\
PSZ2G285.63+72.75 & -2.56 & 2.60 & 2.77 & 0.00 & 0.81 & 1.68 & -2.36 & 2.25\\
PSZ2G286.62-31.24 & -2.33 & 2.31 & 3.55 & 0.00 & 0.63 & 0.10 & -1.52 & 0.89\\
PSZ2G287.96-32.99 & -2.81 & 3.01 & 2.96 & 0.25 & 1.20 & 5.00 & -2.24 & 2.25\\
PSZ2G288.27+39.97 & -2.69 & 2.52 & 2.87 & 0.61 & 0.37 & 5.00 & -2.37 & 2.28\\
PSZ2G289.13+72.19 & -2.92 & 2.36 & 2.91 & 1.17 & 0.12 & 5.00 & -0.38 & 0.25\\
PSZ2G304.65-31.66 & -2.62 & 2.23 & 3.07 & 0.00 & 0.39 & 1.47 & -2.14 & 1.33\\
PSZ2G306.02+34.47 & -2.54 & 2.66 & 2.89 & 0.00 & 1.20 & 5.00 & -1.69 & 1.66\\
PSZ2G309.49+37.31 & -2.40 & 2.65 & 2.79 & 0.00 & 0.80 & 2.24 & -1.51 & 1.34\\
PSZ2G313.33+61.13 & -1.97 & 2.24 & 3.28 & 0.00 & 0.70 & 5.00 & -1.46 & 1.88\\
PSZ2G315.56-37.04 & -2.57 & 2.66 & 2.77 & 0.00 & 0.86 & 2.07 & -2.12 & 2.11\\
PSZ2G318.14-29.57 & -1.79 & 1.85 & 2.77 & 0.00 & 0.51 & 0.13 & -1.19 & 1.33\\
PSZ2G322.63-49.15 & -1.81 & 1.74 & 2.74 & 0.19 & 0.43 & 2.41 & -1.32 & 1.54\\
PSZ2G340.94+35.07 & -2.17 & 2.28 & 3.06 & 0.00 & 0.68 & 5.00 & -1.27 & 1.75\\
PSZ2G341.44-40.19 & -2.63 & 2.76 & 2.74 & 0.00 & 1.20 & 5.00 & -1.80 & 1.75\\
PSZ2G342.33-34.93 & -2.37 & 1.99 & 2.79 & 0.00 & 0.27 & 3.06 & -2.25 & 1.80\\
PSZ2G346.61+35.06 & -2.76 & 2.68 & 3.61 & 0.00 & 0.59 & 0.10 & -0.37 & -0.33\\
PSZ2G347.17-27.36 & -2.60 & 2.60 & 2.80 & 0.17 & 0.61 & 0.92 & -2.28 & 1.60\\
PSZ2G348.43-25.50 & -2.93 & 2.90 & 2.87 & 0.93 & 1.20 & 5.00 & 0.29 & 0.28\\
PSZ2G350.12+45.29 & -2.48 & 2.45 & 3.29 & 0.00 & 0.63 & 4.99 & -2.30 & 1.97\\
PSZ2G355.07+46.20 & -1.63 & 1.98 & 3.57 & 1.28 & 0.64 & 0.10 & -0.86 & 1.58\\
PSZ2G357.43+69.50 & -2.11 & 2.06 & 3.02 & 0.18 & 0.52 & 5.00 & 0.21 & 0.07\\
PSZ2G358.98-67.26 & -2.72 & 2.69 & 2.76 & 0.00 & 0.39 & 5.00 & -1.99 & 2.03\\
\end{longtable}
\endgroup

\clearpage

\begingroup
\begin{longtable}{c|c|c|c|c|c|c|c|c}
    % --- Caption and First Header ---
    \caption{The best-fit parameters describing the radial temperature profiles of each cluster in the form of Equation \ref{eq:kTprof}. The low-mass clusters are listed first, followed by the high-mass clusters. Temperatures are quoted in keV. An asterisk indicates that a fixed value was assumed as described in \S\ref{sec:profs}.}
    \label{tab:longkTtable}
    \\ 
    \hline
    \textbf{Name} & \boldmath{$T_0$} & \boldmath{$\log (r_t/\mathrm{kpc})$} & \boldmath{$a$} & \boldmath{$b$} & \boldmath{$c$} & \boldmath{$\log (r_c/\mathrm{kpc})$} & \boldmath{$a_\mathrm{cool}$} & \boldmath{$T_\mathrm{min}/T_0$} \\ \hline \hline
    \endfirsthead

    % --- Header for every subsequent page --
    \hline
    \textbf{Name} & \boldmath{$T_0$} & \boldmath{$\log (r_t/\mathrm{kpc})$} & \boldmath{$a$} & \boldmath{$b$} & \boldmath{$c$} & \boldmath{$\log (r_c/\mathrm{kpc})$} & \boldmath{$a_\mathrm{cool}$} & \boldmath{$T_\mathrm{min}/T_0$} \\ \hline \hline
    \endhead

    % --- Table Data ---
PSZ2G000.04+45.13 & 6.14 & 2.82$^*$ & 0.0$^*$ & 2.0$^*$ & 0.9$^*$ & 1.69$^*$ & 1.9$^*$ & 0.87\\
PSZ2G006.68-35.55 & 7.21 & 2.50 & 0.30 & 2.0$^*$ & 0.9$^*$ & 1.00 & 0.10 & 1.00\\
PSZ2G007.76-36.83 & 4.92 & 2.76$^*$ & 0.0$^*$ & 2.0$^*$ & 0.9$^*$ & 1.64$^*$ & 1.9$^*$ & 0.15\\
PSZ2G008.80-35.18 & 2.86 & 2.76$^*$ & 0.0$^*$ & 2.0$^*$ & 0.9$^*$ & 1.64$^*$ & 1.9$^*$ & 1.00\\
PSZ2G018.73+23.56 & 4.30 & 2.80$^*$ & 0.0$^*$ & 2.0$^*$ & 0.9$^*$ & 1.68$^*$ & 1.9$^*$ & 1.00\\
PSZ2G018.84+22.43 & 7.37 & 2.79$^*$ & 0.0$^*$ & 2.0$^*$ & 0.9$^*$ & 1.66$^*$ & 1.9$^*$ & 1.00\\
PSZ2G028.63+50.15 & 2.84 & 2.77$^*$ & 0.0$^*$ & 2.0$^*$ & 0.9$^*$ & 1.65$^*$ & 1.9$^*$ & 1.00\\
PSZ2G033.46-48.43 & 15.89 & 3.09 & -0.07 & 4.58 & 0.00 & 2.92 & 0.70 & 0.15\\
PSZ2G037.05-70.55 & 4.20 & 2.74$^*$ & 0.0$^*$ & 2.0$^*$ & 0.9$^*$ & 1.61$^*$ & 1.9$^*$ & 0.30\\
PSZ2G041.43-66.81 & 10.11 & 2.77$^*$ & 0.0$^*$ & 2.0$^*$ & 0.9$^*$ & 1.64$^*$ & 1.9$^*$ & 0.21\\
PSZ2G045.50-37.21 & 2.30 & 2.75$^*$ & 0.0$^*$ & 2.0$^*$ & 0.9$^*$ & 1.63$^*$ & 1.9$^*$ & 1.00\\
PSZ2G047.73-60.15 & 6.19 & 2.80$^*$ & 0.0$^*$ & 2.0$^*$ & 0.9$^*$ & 1.67$^*$ & 1.9$^*$ & 0.15\\
PSZ2G048.75+53.18 & 4.38 & 2.50 & 0.30 & 2.0$^*$ & 0.9$^*$ & 1.79 & 10.00 & 0.40\\
PSZ2G049.32+44.37 & 7.06 & 2.50 & 0.30 & 2.0$^*$ & 0.9$^*$ & 1.92 & 10.00 & 0.65\\
PSZ2G049.69-49.46 & 6.06 & 2.59 & -0.04 & 5.00 & 2.13 & 2.07 & 10.00 & 0.71\\
PSZ2G059.72-46.21 & 20.00 & 4.00 & 0.0$^*$ & 2.0$^*$ & 0.9$^*$ & 2.97 & 1.53 & 0.15\\
PSZ2G062.44-46.43 & 19.87 & 2.71 & -0.20 & 4.98 & 0.14 & 2.95 & 10.00 & 0.30\\
PSZ2G065.32-64.84 & 3.53 & 2.50 & 0.0$^*$ & 2.0$^*$ & 0.9$^*$ & 1.41 & 1.9$^*$ & 0.43\\
PSZ2G065.81-83.77 & 5.34 & 2.77$^*$ & 0.0$^*$ & 2.0$^*$ & 0.9$^*$ & 1.65$^*$ & 1.9$^*$ & 0.15\\
PSZ2G072.40-78.45 & 4.20 & 2.75$^*$ & 0.0$^*$ & 2.0$^*$ & 0.9$^*$ & 1.63$^*$ & 1.9$^*$ & 1.00\\
PSZ2G080.41-33.24 & 20.00 & 2.50 & -0.27 & 0.97 & 1.59 & 2.02 & 10.00 & 0.66\\
PSZ2G083.14+66.57 & 2.15 & 2.71$^*$ & 0.0$^*$ & 2.0$^*$ & 0.9$^*$ & 1.59$^*$ & 1.9$^*$ & 1.00\\
PSZ2G091.40-51.01 & 6.21 & 2.75$^*$ & 0.0$^*$ & 2.0$^*$ & 0.9$^*$ & 1.64$^*$ & 1.9$^*$ & 0.50\\
PSZ2G099.57-58.64 & 2.77 & 2.72$^*$ & 0.0$^*$ & 2.0$^*$ & 0.9$^*$ & 1.60$^*$ & 1.9$^*$ & 1.00\\
PSZ2G113.29-29.69 & 5.04 & 2.50 & 0.0$^*$ & 2.0$^*$ & 0.9$^*$ & 2.15 & 4.56 & 1.00\\
PSZ2G114.79-33.71 & 20.00 & 4.00 & -0.12 & 2.0$^*$ & 0.9$^*$ & 3.07 & 10.00 & 0.70\\
PSZ2G114.90-34.35 & 1.87 & 2.73$^*$ & 0.0$^*$ & 2.0$^*$ & 0.9$^*$ & 1.61$^*$ & 1.9$^*$ & 1.00\\
PSZ2G135.19+57.88 & 15.06 & 2.56 & 0.0$^*$ & 2.0$^*$ & 0.9$^*$ & 2.64 & 10.00 & 0.30\\
PSZ2G137.74-27.08 & 3.95 & 2.76$^*$ & 0.0$^*$ & 2.0$^*$ & 0.9$^*$ & 1.63$^*$ & 1.9$^*$ & 1.00\\
PSZ2G147.11+21.84 & 6.33 & 2.80$^*$ & 0.0$^*$ & 2.0$^*$ & 0.9$^*$ & 1.67$^*$ & 1.9$^*$ & 0.15\\
PSZ2G152.70+25.46 & 2.79 & 2.76$^*$ & 0.0$^*$ & 2.0$^*$ & 0.9$^*$ & 1.63$^*$ & 1.9$^*$ & 1.00\\
PSZ2G162.33+25.03 & 2.45 & 2.75$^*$ & 0.0$^*$ & 2.0$^*$ & 0.9$^*$ & 1.63$^*$ & 1.9$^*$ & 1.00\\
PSZ2G178.94+56.00 & 1.96 & 2.72$^*$ & 0.0$^*$ & 2.0$^*$ & 0.9$^*$ & 1.60$^*$ & 1.9$^*$ & 1.00\\
PSZ2G192.18+56.12 & 13.23 & 2.81$^*$ & 0.0$^*$ & 2.0$^*$ & 0.9$^*$ & 3.08 & 1.9$^*$ & 0.33\\
PSZ2G198.47-23.69 & 3.51 & 2.79$^*$ & 0.0$^*$ & 2.0$^*$ & 0.9$^*$ & 1.66$^*$ & 1.9$^*$ & 1.00\\
PSZ2G200.63-64.71 & 3.28 & 2.74$^*$ & 0.0$^*$ & 2.0$^*$ & 0.9$^*$ & 1.61$^*$ & 1.9$^*$ & 1.00\\
PSZ2G206.22+24.89 & 20.00 & 2.74$^*$ & 0.0$^*$ & 2.0$^*$ & 0.9$^*$ & 2.73 & 1.9$^*$ & 0.15\\
PSZ2G224.38-24.95 & 3.20 & 2.74$^*$ & 0.0$^*$ & 2.0$^*$ & 0.9$^*$ & 1.61$^*$ & 1.9$^*$ & 1.00\\
PSZ2G226.16-21.95 & 9.10 & 2.50 & -0.20 & 2.0$^*$ & 0.9$^*$ & 2.43 & 8.41 & 0.76\\
PSZ2G228.62+68.44 & 3.54 & 2.50 & 0.0$^*$ & 2.0$^*$ & 0.9$^*$ & 1.00 & 9.90 & 1.00\\
PSZ2G261.88+62.85 & 2.08 & 2.73$^*$ & 0.0$^*$ & 2.0$^*$ & 0.9$^*$ & 1.61$^*$ & 1.9$^*$ & 1.00\\
PSZ2G268.30+28.89 & 2.39 & 2.75$^*$ & 0.0$^*$ & 2.0$^*$ & 0.9$^*$ & 1.63$^*$ & 1.9$^*$ & 1.00\\
PSZ2G277.38+47.07 & 4.79 & 2.77$^*$ & 0.0$^*$ & 2.0$^*$ & 0.9$^*$ & 1.63$^*$ & 1.9$^*$ & 0.34\\
PSZ2G283.91+73.87 & 20.00 & 4.00 & 0.30 & 0.64 & 10.00 & 2.63 & 10.00 & 0.18\\
PSZ2G284.59+70.84 & 1.10 & 2.72$^*$ & 0.0$^*$ & 2.0$^*$ & 0.9$^*$ & 1.59$^*$ & 1.9$^*$ & 1.00\\
PSZ2G295.34+23.34 & 13.15 & 3.47 & -0.30 & 2.84 & 0.00 & 1.00 & 7.82 & 1.00\\
PSZ2G302.85-88.63 & 7.48 & 2.79$^*$ & 0.0$^*$ & 2.0$^*$ & 0.9$^*$ & 1.64$^*$ & 1.9$^*$ & 1.00\\
PSZ2G314.26-55.35 & 3.19 & 3.77 & 0.04 & 1.24 & 0.00 & 1.88 & 10.00 & 0.35\\
PSZ2G321.98-47.96 & 6.88 & 2.64 & -0.07 & 5.00 & 1.64 & 1.15 & 10.00 & 0.15\\
PSZ2G322.77+59.52 & 16.22 & 2.50 & 0.04 & 2.0$^*$ & 0.9$^*$ & 3.50 & 0.66 & 0.15\\
PSZ2G324.54-44.97 & 8.87 & 2.50 & 0.30 & 2.0$^*$ & 0.9$^*$ & 2.24 & 2.01 & 0.17\\
PSZ2G336.60-55.43 & 8.28 & 2.50 & 0.30 & 2.0$^*$ & 0.9$^*$ & 1.91 & 10.00 & 0.64\\
PSZ2G340.46-52.20 & 2.40 & 2.74$^*$ & 0.0$^*$ & 2.0$^*$ & 0.9$^*$ & 1.61$^*$ & 1.9$^*$ & 1.00\\
PSZ2G342.51-50.97 & 4.22 & 2.75$^*$ & 0.0$^*$ & 2.0$^*$ & 0.9$^*$ & 1.60$^*$ & 1.9$^*$ & 1.00\\
PSZ2G346.30-30.35 & 2.09 & 2.76$^*$ & 0.0$^*$ & 2.0$^*$ & 0.9$^*$ & 1.63$^*$ & 1.9$^*$ & 1.00\\
PSZ2G346.36-77.71 & 2.21 & 2.73$^*$ & 0.0$^*$ & 2.0$^*$ & 0.9$^*$ & 1.61$^*$ & 1.9$^*$ & 1.00\\
PSZ2G352.28-77.66 & 4.82 & 2.80$^*$ & 0.0$^*$ & 2.0$^*$ & 0.9$^*$ & 1.68$^*$ & 1.9$^*$ & 0.61\\
PSZ2G356.53+28.66 & 7.39 & 2.50 & 0.0$^*$ & 2.0$^*$ & 0.9$^*$ & 2.13 & 1.9$^*$ & 0.32\\
PSZ2G358.21-87.49 & 4.10 & 2.79$^*$ & 0.0$^*$ & 2.0$^*$ & 0.9$^*$ & 1.66$^*$ & 1.9$^*$ & 1.00\\
PSZ2G358.94-70.57 & 2.76 & 2.74$^*$ & 0.0$^*$ & 2.0$^*$ & 0.9$^*$ & 1.61$^*$ & 1.9$^*$ & 1.00\\
\multicolumn{9}{c}{\makebox[\linewidth]{\leaders\hbox{\kern2pt--\kern2pt}\hfill\kern0pt}} \\
PSZ2G000.13+78.04 & 6.83 & 2.83$^*$ & 0.0$^*$ & 2.0$^*$ & 0.9$^*$ & 1.70$^*$ & 1.9$^*$ & 1.00\\
PSZ2G000.40-41.86 & 8.48 & 2.50 & 0.30 & 2.0$^*$ & 0.9$^*$ & 2.18 & 4.71 & 0.46\\
PSZ2G002.82+39.23 & 6.16 & 2.85$^*$ & 0.0$^*$ & 2.0$^*$ & 0.9$^*$ & 1.72$^*$ & 1.9$^*$ & 1.00\\
PSZ2G003.91-42.03 & 3.22 & 2.82$^*$ & 0.0$^*$ & 2.0$^*$ & 0.9$^*$ & 1.69$^*$ & 1.9$^*$ & 1.00\\
PSZ2G003.93-59.41 & 16.20 & 2.50 & 0.30 & 2.0$^*$ & 0.9$^*$ & 2.28 & 7.25 & 0.51\\
PSZ2G006.38+62.03 & 1.84 & 2.81$^*$ & 0.0$^*$ & 2.0$^*$ & 0.9$^*$ & 1.69$^*$ & 1.9$^*$ & 1.00\\
PSZ2G014.09+38.38 & 4.47 & 2.81$^*$ & 0.0$^*$ & 2.0$^*$ & 0.9$^*$ & 1.68$^*$ & 1.9$^*$ & 1.00\\
PSZ2G018.32-28.50 & 6.39 & 2.50 & 0.0$^*$ & 2.0$^*$ & 0.9$^*$ & 1.76 & 1.9$^*$ & 0.48\\
PSZ2G021.10+33.24 & 12.48 & 2.75 & -0.19 & 5.00 & 0.37 & 1.63 & 5.10 & 0.55\\
PSZ2G024.44+22.76 & 5.93 & 2.81$^*$ & 0.0$^*$ & 2.0$^*$ & 0.9$^*$ & 1.69$^*$ & 1.9$^*$ & 1.00\\
PSZ2G026.73-38.94 & 2.79 & 2.85$^*$ & 0.0$^*$ & 2.0$^*$ & 0.9$^*$ & 1.73$^*$ & 1.9$^*$ & 0.93\\
PSZ2G028.89+60.13 & 6.94 & 2.87 & 0.03 & 5.00 & 4.49 & 1.32 & 1.76 & 0.15\\
PSZ2G033.97-76.61 & 5.27 & 2.88$^*$ & 0.0$^*$ & 2.0$^*$ & 0.9$^*$ & 1.75$^*$ & 1.9$^*$ & 1.00\\
PSZ2G039.85-39.96 & 20.00 & 4.00 & 0.08 & 0.10 & 0.00 & 2.65 & 1.93 & 0.15\\
PSZ2G041.45+29.10 & 9.05 & 2.86$^*$ & 0.0$^*$ & 2.0$^*$ & 0.9$^*$ & 1.74$^*$ & 1.9$^*$ & 0.15\\
PSZ2G045.13+67.78 & 3.24 & 2.81$^*$ & 0.0$^*$ & 2.0$^*$ & 0.9$^*$ & 1.69$^*$ & 1.9$^*$ & 0.58\\
PSZ2G047.71-59.47 & 9.57 & 2.50 & 0.27 & 2.0$^*$ & 0.9$^*$ & 2.34 & 10.00 & 0.44\\
PSZ2G049.18+65.05 & 3.58 & 2.81$^*$ & 0.0$^*$ & 2.0$^*$ & 0.9$^*$ & 1.68$^*$ & 1.9$^*$ & 1.00\\
PSZ2G049.22+30.87 & 9.71 & 3.05 & -0.11 & 5.00 & 7.69 & 1.89 & 4.37 & 0.68\\
PSZ2G054.99+53.41 & 6.64 & 2.84 & 0.14 & 5.00 & 1.42 & 1.96 & 10.00 & 0.51\\
PSZ2G055.59+31.85 & 18.41 & 3.61 & -0.12 & 1.49 & 9.28 & 1.00 & 0.41 & 0.15\\
PSZ2G055.95-34.89 & 13.03 & 2.50 & 0.30 & 2.0$^*$ & 0.9$^*$ & 3.36 & 9.94 & 1.00\\
PSZ2G057.08-74.45 & 7.18 & 2.82$^*$ & 0.0$^*$ & 2.0$^*$ & 0.9$^*$ & 1.70$^*$ & 1.9$^*$ & 0.15\\
PSZ2G057.73+51.58 & 4.08 & 2.83$^*$ & 0.0$^*$ & 2.0$^*$ & 0.9$^*$ & 1.71$^*$ & 1.9$^*$ & 1.00\\
PSZ2G059.81-39.09 & 5.61 & 2.82$^*$ & 0.0$^*$ & 2.0$^*$ & 0.9$^*$ & 1.69$^*$ & 1.9$^*$ & 0.82\\
PSZ2G067.17+67.46 & 9.33 & 3.35 & 0.08 & 0.62 & 0.00 & 1.74 & 2.67 & 0.41\\
PSZ2G067.52+34.75 & 3.71 & 2.81$^*$ & 0.0$^*$ & 2.0$^*$ & 0.9$^*$ & 1.69$^*$ & 1.9$^*$ & 0.90\\
PSZ2G070.08-31.79 & 7.21 & 4.00 & 0.0$^*$ & 2.0$^*$ & 0.9$^*$ & 1.00 & 1.9$^*$ & 1.00\\
PSZ2G073.97-27.82 & 6.33 & 2.91$^*$ & 0.0$^*$ & 2.0$^*$ & 0.9$^*$ & 1.79$^*$ & 1.9$^*$ & 1.00\\
PSZ2G074.75-24.59 & 7.84 & 2.81$^*$ & 0.0$^*$ & 2.0$^*$ & 0.9$^*$ & 1.69$^*$ & 1.9$^*$ & 1.00\\
PSZ2G083.86+85.09 & 7.12 & 2.83$^*$ & 0.0$^*$ & 2.0$^*$ & 0.9$^*$ & 1.71$^*$ & 1.9$^*$ & 0.15\\
PSZ2G092.16-66.01 & 7.54 & 2.84$^*$ & 0.0$^*$ & 2.0$^*$ & 0.9$^*$ & 1.72$^*$ & 1.9$^*$ & 1.00\\
PSZ2G092.71+73.46 & 13.24 & 2.98 & -0.24 & 5.00 & 2.77 & 1.72 & 9.99 & 0.68\\
PSZ2G097.72+38.12 & 20.00 & 4.00 & 0.10 & 0.61 & 0.20 & 3.05 & 5.55 & 0.29\\
PSZ2G101.52-29.98 & 4.53 & 2.81$^*$ & 0.0$^*$ & 2.0$^*$ & 0.9$^*$ & 1.69$^*$ & 1.9$^*$ & 1.00\\
PSZ2G104.71-54.54 & 5.26 & 2.81$^*$ & 0.0$^*$ & 2.0$^*$ & 0.9$^*$ & 1.70$^*$ & 1.9$^*$ & 0.15\\
PSZ2G113.81+44.35 & 8.04 & 2.50 & 0.0$^*$ & 2.0$^*$ & 0.9$^*$ & 1.83 & 10.00 & 0.15\\
PSZ2G114.99+70.36 & 4.80 & 3.12 & 0.30 & 5.00 & 3.11 & 2.16 & 10.00 & 0.56\\
PSZ2G118.58+28.57 & 9.00 & 2.76 & 0.12 & 5.00 & 0.99 & 1.98 & 10.00 & 0.50\\
PSZ2G124.20-36.48 & 13.47 & 3.52 & -0.30 & 4.57 & 0.00 & 1.26 & 1.42 & 0.15\\
PSZ2G125.30-27.99 & 2.50 & 2.82$^*$ & 0.0$^*$ & 2.0$^*$ & 0.9$^*$ & 1.69$^*$ & 1.9$^*$ & 1.00\\
PSZ2G127.44-34.74 & 6.16 & 2.83$^*$ & 0.0$^*$ & 2.0$^*$ & 0.9$^*$ & 1.69$^*$ & 1.9$^*$ & 1.00\\
PSZ2G140.63+29.45 & 8.80 & 2.95 & -0.18 & 3.34 & 3.76 & 2.16 & 4.53 & 0.73\\
PSZ2G143.62+42.61 & 3.02 & 2.82$^*$ & 0.0$^*$ & 2.0$^*$ & 0.9$^*$ & 1.69$^*$ & 1.9$^*$ & 1.00\\
PSZ2G145.19+32.14 & 4.07 & 2.81$^*$ & 0.0$^*$ & 2.0$^*$ & 0.9$^*$ & 1.69$^*$ & 1.9$^*$ & 1.00\\
PSZ2G149.39-36.84 & 20.00 & 4.00 & 0.0$^*$ & 2.0$^*$ & 0.9$^*$ & 2.80 & 1.9$^*$ & 0.29\\
PSZ2G149.75+34.68 & 17.07 & 3.04 & 0.10 & 5.00 & 0.91 & 2.87 & 0.61 & 0.15\\
PSZ2G150.90-39.05 & 4.14 & 2.82$^*$ & 0.0$^*$ & 2.0$^*$ & 0.9$^*$ & 1.69$^*$ & 1.9$^*$ & 1.00\\
PSZ2G153.00-58.26 & 7.41 & 2.50 & 0.30 & 2.0$^*$ & 0.9$^*$ & 2.04 & 10.00 & 0.64\\
PSZ2G159.91-73.50 & 20.00 & 2.73 & 0.30 & 5.00 & 1.35 & 2.69 & 1.93 & 0.17\\
PSZ2G161.94-48.17 & 3.91 & 2.86$^*$ & 0.0$^*$ & 2.0$^*$ & 0.9$^*$ & 1.73$^*$ & 1.9$^*$ & 1.00\\
PSZ2G162.49-71.98 & 20.00 & 2.58 & -0.30 & 5.00 & 0.48 & 2.96 & 10.00 & 0.42\\
PSZ2G163.69+53.52 & 6.59 & 2.50 & 0.30 & 2.0$^*$ & 0.9$^*$ & 1.68 & 2.87 & 0.15\\
PSZ2G166.09+43.38 & 8.87 & 3.06 & 0.02 & 5.00 & 6.62 & 1.71 & 0.10 & 1.00\\
PSZ2G166.62+42.13 & 13.01 & 2.50 & 0.30 & 2.0$^*$ & 0.9$^*$ & 2.23 & 10.00 & 0.15\\
PSZ2G175.69-85.98 & 20.00 & 3.70 & 0.09 & 0.87 & 10.00 & 2.41 & 10.00 & 0.30\\
PSZ2G176.25-52.57 & 9.48 & 2.86$^*$ & 0.0$^*$ & 2.0$^*$ & 0.9$^*$ & 1.74$^*$ & 1.9$^*$ & 0.15\\
PSZ2G180.60+76.65 & 5.21 & 2.70 & 0.16 & 5.00 & 1.64 & 1.79 & 10.00 & 0.51\\
PSZ2G182.59+55.83 & 12.83 & 2.50 & 0.0$^*$ & 2.0$^*$ & 0.9$^*$ & 2.30 & 4.84 & 0.54\\
PSZ2G187.53+21.92 & 20.00 & 3.05 & -0.05 & 1.45 & 0.93 & 2.90 & 10.00 & 0.41\\
PSZ2G189.53-25.10 & 4.52 & 2.98 & 0.24 & 5.00 & 4.24 & 1.90 & 10.00 & 0.47\\
PSZ2G195.75-24.32 & 15.53 & 3.41 & -0.30 & 3.33 & 0.00 & 1.55 & 10.00 & 0.50\\
PSZ2G200.95-28.16 & 5.91 & 2.76 & 0.08 & 5.00 & 1.69 & 1.15 & 0.10 & 1.00\\
PSZ2G208.60-26.00 & 9.38 & 2.85 & 0.08 & 5.00 & 4.13 & 1.34 & 9.86 & 0.18\\
PSZ2G208.80-30.67 & 10.13 & 2.74 & -0.24 & 5.00 & 3.59 & 1.51 & 9.78 & 0.15\\
PSZ2G212.82-84.04 & 14.94 & 2.74 & 0.30 & 5.00 & 4.30 & 2.67 & 2.74 & 0.29\\
PSZ2G214.61-22.70 & 8.60 & 2.86$^*$ & 0.0$^*$ & 2.0$^*$ & 0.9$^*$ & 1.73$^*$ & 1.9$^*$ & 0.68\\
PSZ2G215.19-49.65 & 20.00 & 2.86$^*$ & 0.0$^*$ & 2.0$^*$ & 0.9$^*$ & 2.11 & 1.9$^*$ & 0.15\\
PSZ2G215.61+22.61 & 3.55 & 2.82$^*$ & 0.0$^*$ & 2.0$^*$ & 0.9$^*$ & 1.69$^*$ & 1.9$^*$ & 1.00\\
PSZ2G218.81+35.51 & 8.55 & 2.54 & -0.09 & 2.49 & 1.42 & 1.04 & 10.00 & 0.15\\
PSZ2G219.88+22.83 & 8.28 & 2.84$^*$ & 0.0$^*$ & 2.0$^*$ & 0.9$^*$ & 1.71$^*$ & 1.9$^*$ & 0.15\\
PSZ2G220.11+22.91 & 4.82 & 2.50 & 0.0$^*$ & 2.0$^*$ & 0.9$^*$ & 1.18 & 9.98 & 0.56\\
PSZ2G222.99-65.70 & 5.34 & 2.85$^*$ & 0.0$^*$ & 2.0$^*$ & 0.9$^*$ & 1.72$^*$ & 1.9$^*$ & 1.00\\
PSZ2G224.00+69.33 & 13.47 & 3.54 & -0.16 & 4.10 & 0.00 & 1.55 & 9.94 & 0.15\\
PSZ2G225.48+29.41 & 4.68 & 2.81$^*$ & 0.0$^*$ & 2.0$^*$ & 0.9$^*$ & 1.68$^*$ & 1.9$^*$ & 0.47\\
PSZ2G226.75+48.95 & 17.08 & 3.78 & 0.30 & 0.10 & 0.28 & 2.25 & 3.13 & 0.30\\
PSZ2G244.71+32.50 & 7.30 & 2.50 & 0.30 & 2.0$^*$ & 0.9$^*$ & 1.92 & 3.17 & 0.15\\
PSZ2G249.38+33.26 & 9.65 & 3.89 & -0.13 & 5.00 & 0.00 & 1.54 & 5.45 & 0.72\\
PSZ2G250.89-36.24 & 9.96 & 2.50 & 0.30 & 2.0$^*$ & 0.9$^*$ & 2.33 & 6.14 & 0.44\\
PSZ2G253.13+57.49 & 3.46 & 2.81$^*$ & 0.0$^*$ & 2.0$^*$ & 0.9$^*$ & 1.69$^*$ & 1.9$^*$ & 1.00\\
PSZ2G253.48-33.72 & 5.34 & 2.70 & 0.30 & 2.0$^*$ & 0.9$^*$ & 1.33 & 10.00 & 0.15\\
PSZ2G256.53-65.70 & 17.44 & 2.71 & -0.30 & 5.00 & 2.79 & 3.50 & 0.20 & 0.15\\
PSZ2G257.32-22.19 & 9.33 & 3.05 & -0.14 & 5.00 & 6.51 & 1.42 & 9.79 & 0.15\\
PSZ2G263.14-23.41 & 15.62 & 3.28 & -0.23 & 3.50 & 0.00 & 1.69 & 10.00 & 0.74\\
PSZ2G263.68-22.55 & 11.86 & 2.50 & 0.30 & 2.0$^*$ & 0.9$^*$ & 2.14 & 4.55 & 0.30\\
PSZ2G280.17+47.83 & 11.43 & 2.50 & 0.30 & 2.0$^*$ & 0.9$^*$ & 2.36 & 10.00 & 0.53\\
PSZ2G285.63+72.75 & 7.45 & 2.50 & 0.30 & 2.0$^*$ & 0.9$^*$ & 1.69 & 10.00 & 0.15\\
PSZ2G286.62-31.24 & 5.10 & 2.99 & 0.30 & 2.0$^*$ & 0.9$^*$ & 2.14 & 7.90 & 0.52\\
PSZ2G287.96-32.99 & 3.93 & 2.84$^*$ & 0.0$^*$ & 2.0$^*$ & 0.9$^*$ & 1.72$^*$ & 1.9$^*$ & 1.00\\
PSZ2G288.27+39.97 & 5.44 & 2.87$^*$ & 0.0$^*$ & 2.0$^*$ & 0.9$^*$ & 1.75$^*$ & 1.9$^*$ & 1.00\\
PSZ2G289.13+72.19 & 7.02 & 2.58 & 0.30 & 2.0$^*$ & 0.9$^*$ & 1.99 & 10.00 & 0.15\\
PSZ2G304.65-31.66 & 7.41 & 2.95 & 0.08 & 5.00 & 1.59 & 1.03 & 5.13 & 0.97\\
PSZ2G306.02+34.47 & 3.16 & 2.82$^*$ & 0.0$^*$ & 2.0$^*$ & 0.9$^*$ & 1.69$^*$ & 1.9$^*$ & 1.00\\
PSZ2G309.49+37.31 & 7.39 & 2.86$^*$ & 0.0$^*$ & 2.0$^*$ & 0.9$^*$ & 1.75$^*$ & 1.9$^*$ & 1.00\\
PSZ2G313.33+61.13 & 11.57 & 3.16 & -0.01 & 4.15 & 9.46 & 1.90 & 10.00 & 0.85\\
PSZ2G315.56-37.04 & 5.68 & 2.83$^*$ & 0.0$^*$ & 2.0$^*$ & 0.9$^*$ & 1.71$^*$ & 1.9$^*$ & 1.00\\
PSZ2G318.14-29.57 & 20.00 & 2.61 & -0.30 & 2.34 & 2.45 & 2.08 & 10.00 & 0.52\\
PSZ2G322.63-49.15 & 4.74 & 2.81$^*$ & 0.0$^*$ & 2.0$^*$ & 0.9$^*$ & 1.68$^*$ & 1.9$^*$ & 0.77\\
PSZ2G340.94+35.07 & 5.59 & 2.88$^*$ & 0.0$^*$ & 2.0$^*$ & 0.9$^*$ & 1.75$^*$ & 1.9$^*$ & 0.52\\
PSZ2G341.44-40.19 & 2.85 & 2.81$^*$ & 0.0$^*$ & 2.0$^*$ & 0.9$^*$ & 1.68$^*$ & 1.9$^*$ & 1.00\\
PSZ2G342.33-34.93 & 20.00 & 2.50 & -0.20 & 5.00 & 0.13 & 3.16 & 10.00 & 0.46\\
PSZ2G346.61+35.06 & 20.00 & 2.92 & 0.13 & 5.00 & 1.92 & 3.43 & 10.00 & 0.37\\
PSZ2G347.17-27.36 & 12.05 & 2.50 & 0.30 & 2.0$^*$ & 0.9$^*$ & 2.31 & 10.00 & 0.50\\
PSZ2G348.43-25.50 & 3.82 & 2.84$^*$ & 0.0$^*$ & 2.0$^*$ & 0.9$^*$ & 1.72$^*$ & 1.9$^*$ & 1.00\\
PSZ2G350.12+45.29 & 4.18 & 2.83$^*$ & 0.0$^*$ & 2.0$^*$ & 0.9$^*$ & 1.70$^*$ & 1.9$^*$ & 1.00\\
PSZ2G355.07+46.20 & 20.00 & 2.50 & -0.15 & 0.37 & 0.00 & 3.04 & 0.52 & 0.24\\
PSZ2G357.43+69.50 & 5.66 & 2.84$^*$ & 0.0$^*$ & 2.0$^*$ & 0.9$^*$ & 1.71$^*$ & 1.9$^*$ & 1.00\\
PSZ2G358.98-67.26 & 3.77 & 2.83$^*$ & 0.0$^*$ & 2.0$^*$ & 0.9$^*$ & 1.71$^*$ & 1.9$^*$ & 1.00\\
\end{longtable}
\endgroup

\end{document}